\RequirePackage{fix-cm}
\PassOptionsToPackage{sort&compress}{natbib}
\documentclass[num-refs]{wiley-article}
\renewcommand{\Authfont}{%
    \fontsize{10pt}{15pt}\selectfont\bfseries\raggedright
}

\makeatletter
\patchcmd{\maketitle}
  {\fontsize{18\p@}{23\p@}}
  {\fontsize{16\p@}{23\p@}}
  {}{\typeout{Warning: Title font patch failed}}
\makeatother

\usepackage[T1]{fontenc}
\usepackage{siunitx}
\usepackage{xr}
\usepackage{setspace}
\usepackage{booktabs}

\newif\ifsupplement
\supplementfalse

\papertype{Original Article}
\paperfield{Advanced Materials}

\title{Low-Temperature Synthesis of Graphene-Confined Two-Dimensional Metal Iodides}

\blfootnote{\textbf{Keywords:} two-dimensional materials;
graphene oxide; van der Waals confinement; metal iodides;
wet-chemical synthesis; graphene heterostructures}

\author[1,2,3,6]{Viera Sk\'akalov\'a}
\author[3]{Thuy An Bui}
\author[1,2]{Peter Kotrusz}
\author[4]{Marcin Kurpas}
\author[12]{Martin Luk\'a\v{c}}
\author[5]{Paulina Jureczko}
\author[5,12,6]{Martin Gmitra}
\author[1]{Marian Precner}
\author[1]{Peter Hut\'ar}
\author[1,2]{Martin Hulman}
\author[8]{Philipp Kraus}
\author[8]{Janina Maultzsch}
\author[3]{Clemens Mangler}
\author[1]{Igor Píš}
\author[9]{Federica Bondino}
\author[10]{Karol Hricovini}
\author[10]{Christine Richter}
\author[6]{Sarath Sasi}
\author[6]{J\'an Min\'ar}
\author[11]{Peter Bencok}
\author[7]{Manuel Längle}
\author[3]{Kimmo Mustonen}

\affil[1]{Institute of Electrical Engineering of SAS,
84104 Bratislava, Slovakia}

\affil[2]{Danubia NanoTech s.r.o., 84104 Bratislava, Slovakia}

\affil[3]{University of Vienna, Faculty of Physics,
1090 Vienna, Austria}

\affil[4]{Institute of Physics,
University of Silesia in Katowice,
41-500 Chorz\'{o}w, Poland}

\affil[5]{Institute of Experimental Physics of SAS,
04001 Ko\v{s}ice, Slovakia}

\affil[6]{University of West Bohemia in Pilsen,
Pilsen, Czechia}

\affil[7]{Universit\'e Paris-Saclay, CNRS,
Laboratoire de Physique des Solides,
Orsay, France}

\affil[8]{Friedrich-Alexander-Universit\"at
Erlangen-N\"urnberg (FAU), Department of Physics,
D-91058 Erlangen, Germany}

\affil[9]{CNR – Istituto Officina dei Materiali (IOM), S.S. 14 km 163.5, Trieste 34149, Italy}

\affil[10]{CY Cergy Paris Universit\'e,
CEA, LIDYL, France}

\affil[11]{Diamond Light Source Ltd,
Didcot, Oxfordshire, UK}

\affil[12]{Institute of Physics,
Pavol Jozef \v{S}af\'arik University in Ko\v{s}ice,
04001 Ko\v{s}ice, Slovakia}

\corraddress{Viera Sk\'akalov\'a, 
Institute of Electrical Engineering of SAS, 84104 Bratislava, Slovakia\\
Kimmo Mustonen, University of Vienna,
Faculty of Physics, 1090 Vienna, Austria}

\corremail{viera.skakalova@savba.sk;
kimmo.mustonen@univie.ac.at}

\runningauthor{Sk\'akalov\'a et al.}

\begin{document}

\captionsetup{
    justification=justified,
    singlelinecheck=false
}

\begin{frontmatter}

\maketitle

\begin{abstract}
Two-dimensional (2D) materials are commonly obtained by exfoliation or epitaxial growth, leaving many theoretically predicted compounds difficult to access experimentally. Here, we demonstrate synthesis in graphene oxide (SinGO), a low-temperature wet-chemical approach that produces 2D metal iodides directly between graphene layers during the reduction of graphene oxide. By varying the metal salt precursor, we synthesize eight graphene-confined metal iodides comprising monoiodides, diiodides, and triiodides. Atomic-resolution scanning transmission electron microscopy establishes their distinct crystal structures, complemented by electron energy-loss spectroscopy and X-ray absorption spectroscopy for chemical characterization. By combining material synthesis and encapsulation in a single process, SinGO provides a versatile route to graphene-confined 2D metal iodides, with potential applicability to other material systems.
\end{abstract}

\end{frontmatter}

\clearpage

\section*{Author affiliations}

\makeatletter
\begingroup
\wiley@affilmetadata
\endgroup
\makeatother

\clearpage

\normalsize
\justifying
\setstretch{1.4}

\section{Introduction}
Many experimentally investigated two-dimensional (2D) materials originate from naturally layered bulk crystals and are obtained by exfoliation or epitaxial growth. Consequently, much of the theoretically predicted chemical space \cite{Mounet2018, haastrup_computational_2018}, including metastable phases and compounds that do not form layered structures under ambient conditions, remains experimentally unexplored. Functional 2D heterostructures are likewise most commonly fabricated by sequential transfer and manual stacking of individually prepared layers \cite{wang_atomic_2026, geim_van_2013}. Although remarkably successful, this approach requires pre-existing 2D materials and becomes increasingly challenging for compounds that are chemically unstable or difficult to isolate as free-standing monolayers \cite{shcherbakov_raman_2018, zhang_degradation_2022, wang_degradation_2016}. An attractive alternative, particularly for applications requiring large quantities of material, is to synthesize the active material directly within its final graphene-based heterostructure.

This kind of van der Waals (vdW) confinement between inert atomic layers provides a unique reaction environment in which the surrounding graphene simultaneously define the reaction volume, stabilize the reaction products, and form the resulting heterostructure. The ability of graphene to promote the formation of unusual ionic crystals has been demonstrated by for instance the synthesis of 2D Na--Cl compounds with unconventional stoichiometries on graphitic surfaces and within graphene oxide membranes \cite{shi_two-dimensional_2018, yi_two-dimensional_2025}. Recent studies have shown that reactions inside few-layer graphene can produce otherwise inaccessible 2D metal chloride polymorphs \cite{liu_molybdenum_2023,lin_polymorphic_2021} and stabilize other non-equilibrium phases \cite{lin_alkali_2024, langle_two-dimensional_2024}. We previously demonstrated that a monolayer of the high-temperature $\beta$-CuI phase can be synthesized directly between graphene oxide layers (GO) during the reduction process, yielding a graphene-confined 2D material that is normally unstable under ambient conditions \cite{mustonen_toward_2022}.

In the present work, we use the term Synthesis in Graphene Oxide (SinGO) for the low-temperature method first demonstrated with graphene-confined $\beta$-CuI and subsequently applied to AgI; the latter system enabled direct observation of melting in a two-dimensional covalent crystal~\cite{mustonen2025science}. Here, we demonstrate its applicability to a broader family of graphene-confined metal iodides. By varying only the metal salt precursor, monoiodide, diiodide, and triiodide compounds crystallize directly within reduced graphene oxide (rGO) films during the reduction process. Atomic-resolution scanning transmission electron microscopy (STEM), electron energy-loss spectroscopy (EELS), and density functional theory (DFT) calculations reveal a rich variety of confined crystal structures, including compounds predicted to exhibit semiconducting, metallic, and magnetic behavior. The synthesis also produces sufficient material for X-ray absorption and Raman spectroscopies, as well as electrical transport measurements, providing complementary insights into the structural and electronic properties of the resulting films. The ability to access such diverse materials under essentially identical synthesis conditions opens new opportunities for systematically investigating the interplay between chemical composition, crystal structure, and physical properties under 2D confinement.

\section{Synthesis in graphene oxide (SinGO)}
The SinGO process combines the reduction of graphene oxide (GO) with the formation of metal iodides between adjacent graphene sheets. In a typical synthesis, an aqueous GO suspension is first deposited onto a substrate or vacuum-filtered through a polycarbonate membrane. The metal salt precursor is subsequently introduced into the deposited GO layers, followed by treatment with hydroiodic acid (HI). For membrane-filtered samples, the precursor and acid treatments are carried out at approximately 0~$^\circ$C to slow down the reactions. The HI treatment simultaneously reduces GO and supplies the iodide ions required for metal iodide formation. During reduction, the interlayer spacing of GO can contract by approximately a factor of 2.5, bringing adjacent graphene sheets closer together~\cite{Kim2017GOspacing}. We propose that this contraction confines the reaction products and promotes their crystallization into 2D structures. The overall process is schematically represented by

\begin{equation}
\mathrm{GO} + \mathrm{metal\ salt} + \mathrm{HI}
\longrightarrow
\mathrm{rGO}/\mathrm{MI}_{x} + \mathrm{byproducts},
\label{Eq:SinGO}
\end{equation}

\noindent where MI$_x$ denotes the metal iodide formed within the rGO structure.\newline

\begin{figure}[!b]
\centering
\includegraphics[width=0.85\textwidth]{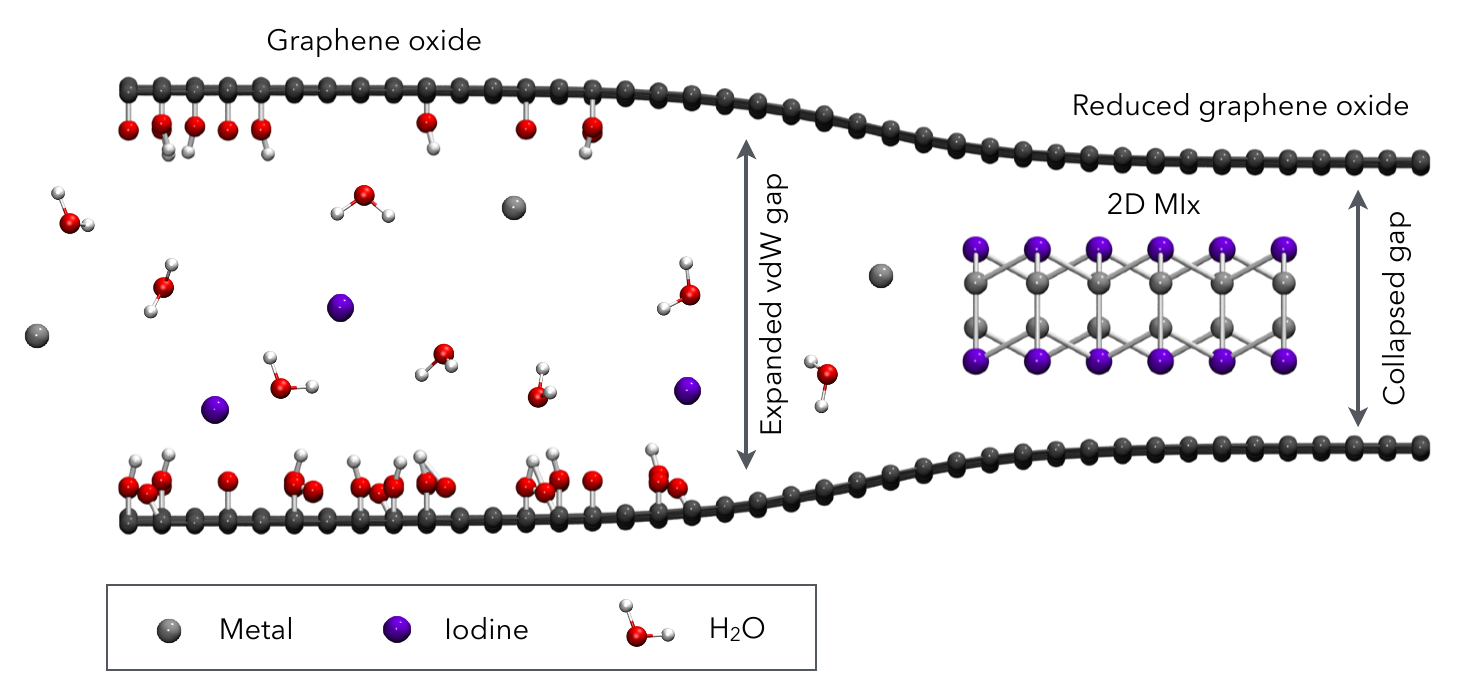}
\caption{\textbf{Schematic illustration of the proposed SinGO process.} During hydroiodic acid reduction of graphene oxide, metal iodides crystallize within the collapsing interlayer gaps. The resulting crystals become encapsulated between adjacent reduced graphene oxide sheets, producing graphene-confined 2D heterostructures in a low-temperature wet-chemical process.}
\label{fig:SinGO}
\end{figure}

\noindent The defining characteristic of SinGO is that the 2D material is synthesized directly within its final graphene-based heterostructure. Unlike conventional fabrication methods based on the transfer and stacking of independently prepared crystals, the synthesis and encapsulation occur in a single wet-chemical process, as illustrated in Figure~\ref{fig:SinGO}. The synthesis requires no high-temperature processing and is compatible with different sample geometries, ranging from individual metal iodide monolayers confined between overlapping graphene flakes to nanometer-thick films on substrates and free-standing foils several micrometers thick~\cite{mustonen_toward_2022}. In combination with deposition methods such as spin or spray coating, SinGO could also be applied to temperature-sensitive substrates that cannot withstand conventional high-temperature synthesis.

To investigate the generality of the method, we selected eight metal iodides based on the computational surveys of 2D materials reported in Refs.~\citenum{Mounet2018} and \citenum{haastrup_computational_2018}. Using the same synthesis protocol and varying only the metal salt precursor (see Methods for detail), we obtained graphene-confined monoiodides, diiodides, and triiodides with different crystal structures and predicted electronic and magnetic properties. The compounds and their DFT-predicted properties are summarized in Table~\ref{tab:MIx_summary}.

\begin{table}[!b]
\centering
\caption{\textbf{DFT-predicted electronic and magnetic properties of 2D MI$_x$ compounds.} Band-gap values are listed in the order of Refs.~\citenum{Mounet2018} and~\citenum{haastrup_computational_2018}. AFM, FM, and NM denote antiferromagnetic, ferromagnetic, and nonmagnetic states, respectively. For MnI$_2$, the differing magnetic predictions (AFM; FM) follow the same reference order. The magnetic classifications are theoretical predictions.}
\label{tab:MIx_summary}
\begin{threeparttable}
\centering
\begin{tabular}{@{}lccc@{}}
\headrow
Compound & Layer group & DFT band gap (eV) &
\shortstack{Magnetic order} \\

CuI     & p-3m1 & 2.0 ; 1.79   & NM \\
AgI     & p-3m1 & 2.78 ; 2.78  & NM \\
NiI$_2$ & p-3m1 & 0.3 ; 1.904  & FM \\
CoI$_2$ & p-3m1 & 0 ; --       & AFM \\
FeI$_2$ & p-3m1 & 0 ; 0        & FM \\
MnI$_2$ & p-3m1 & 1.4 ; 3.311  & AFM ; FM \\
CrI$_3$ & p-31m & 0.7 ; 0      & FM \\
BiI$_3$ & p-31m & -- ; 2.11    & NM \\
\hline
\end{tabular}
\end{threeparttable}
\end{table}
\clearpage
\section{Structural and chemical characterization}
%
\subsection{Atomic structure and graphene confinement}
\begin{figure}[t!]
\centering
\includegraphics[width=1.0\textwidth]{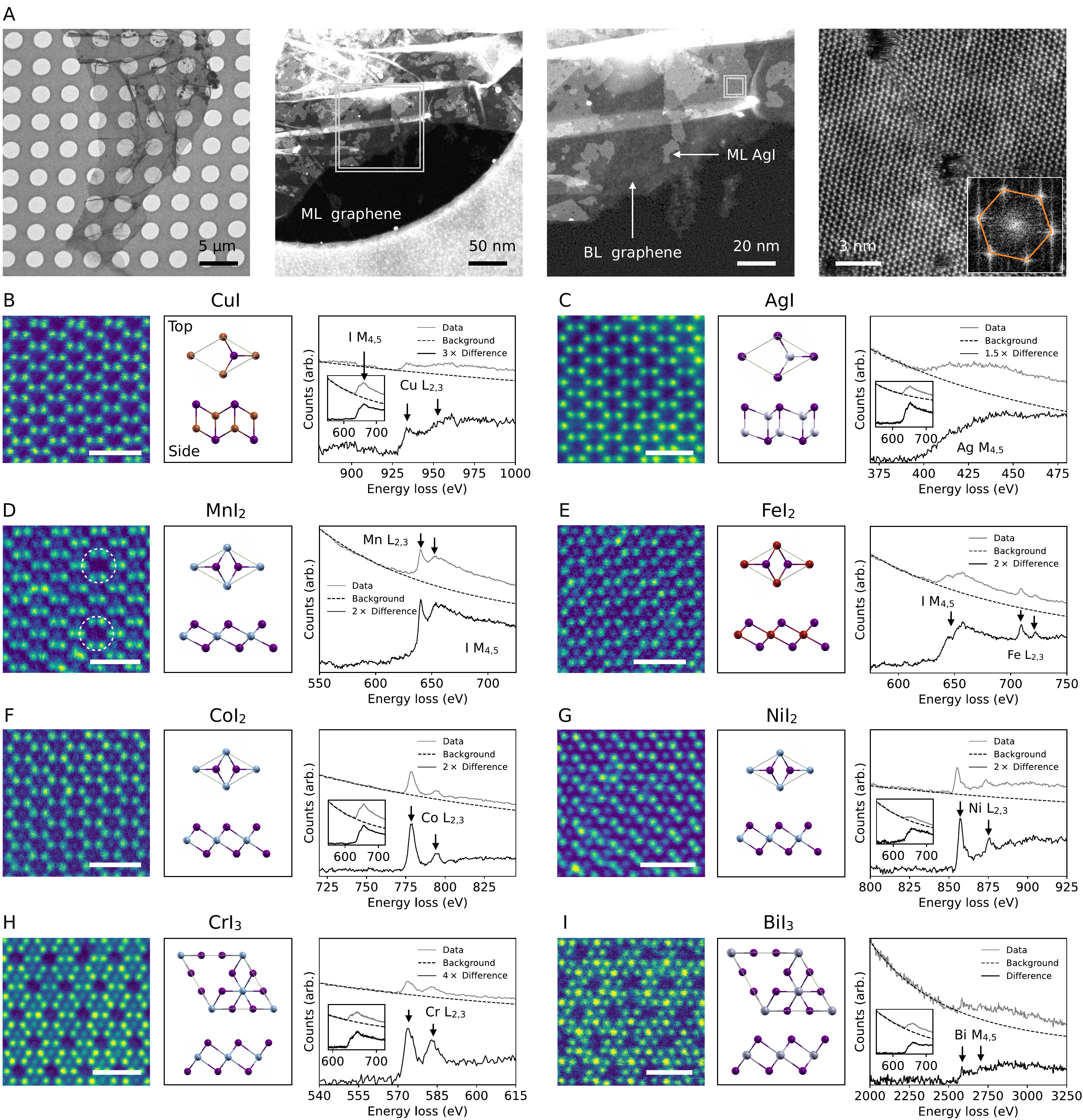}
\caption{\textbf{Atomic structure of graphene-confined metal iodides synthesized by SinGO.} \textbf{A} The top row follows a representative few-layer rGO flake containing AgI from the micrometer to the atomic scale. From left to right: Ronchigram camera image of an exfoliated AgI-rGO flake, STEM-HAADF overview image, enlarged view of the highlighted region, and an atomically resolved STEM-HAADF image with the corresponding Fourier transform shown in the inset. \textbf{B-I} Summarize the observed monoiodide, diiodide, and triiodide compounds. For each material, the left panel shows an atomic-resolution STEM-HAADF image, the center panel the corresponding DFT-relaxed structural model, and the right panel an EELS spectrum providing elemental information. In panel D the circles highlight electron beam induced Mn vacancies. Insets in the EELS panels show the iodine M$_{4,5}$ core-loss edge when its separation from the metal L$_{2,3}$ edge exceeds the recorded energy window. For MnI$_2$, the Mn L$_{2,3}$ edges overlap with the iodine edge, whereas for FeI$_2$, the Fe L$_{2,3}$ edges appear on its higher-energy tail. For BiI$_3$, the EELS spectrum was acquired from a 2D Bi crystal formed by electron-beam-induced decomposition rather than from pristine BiI$_3$ (see Figure~\ref{fig:supplement_2DBi}). All STEM scale bars are 1~nm unless otherwise indicated.}
\label{fig:STEM}
\end{figure}

To determine the atomic structures of the synthesized compounds and their location within the rGO films, we employed high-angle annular dark-field scanning transmission electron microscopy (STEM-HAADF) and electron energy-loss spectroscopy (EELS; see Methods). Figure~\ref{fig:STEM} summarizes the atomic structures of the synthesized metal iodides. The top row shows a representative few-layer rGO flake containing 2D AgI monolayers, imaged from the micrometer to the atomic scale. The overview images reveal regions with several distinct STEM-HAADF contrast levels. While large domains display a nearly uniform contrast characteristic of a single AgI layer (see also Figure~\ref{fig:interconnected}), other regions appear noticeably brighter. We attribute these higher-intensity regions not to multilayer AgI crystals, but to independent AgI monolayers trapped between different overlapping graphene planes, similar to graphene-encapsulated CuI in our earlier work~\cite{mustonen_toward_2022}.

More generally, STEM observations show that metal iodides are found almost exclusively in regions where two or more rGO layers overlap, whereas monolayer regions generally remain devoid of metal iodide crystals (see Figures~\ref{fig:STEM}A and~\ref{fig:interconnected}). On the rare occasions when metal iodides are observed on monolayer graphene, their pronounced electron-beam sensitivity makes atomic-resolution characterization practically impossible, as demonstrated for AgI in Supplementary Figure~\ref{fig:supplement_AgIdecomposing}. We therefore conclude that the metal iodide crystals characterized here are confined between graphene layers. The importance of encapsulation for MI$_x$ stability was also demonstrated in our recent study of 2D AgI melting~\cite{mustonen2025science}, where graphene confinement was essential for observing the phase transition.

The atomic-resolution STEM-HAADF images agree well with the corresponding DFT-relaxed structural models, supporting the identification of the observed crystal structures. EELS spectra provide complementary elemental information through characteristic core-loss edges and were acquired from the same crystallites, except for BiI$_3$, where the spectrum originates from beam-induced 2D Bi. The lattice constants listed in Table~\ref{tab:MIx_lattice_constant} were determined from the projected crystal periodicity using either Fourier analysis of atomic-resolution STEM-HAADF images or nanobeam electron diffraction (NBED), with the surrounding graphene lattice (2.46~\AA) serving as an internal calibration reference in both cases. NBED was used for CuI, AgI, MnI$_2$, and CoI$_2$, yielding smaller experimental uncertainties. The measured values agree well with the DFT predictions for all experimentally realized compounds, with small deviations potentially arising from encapsulation-related vdW pressure, lattice commensurability with graphene, and charge transfer. The larger uncertainties for the remaining compounds primarily reflect differences in the quality of the atomic-resolution image datasets, including residual specimen tilt and the extent of crystalline regions available for analysis.
\clearpage

\noindent The metal iodide crystallites range from a few to approximately 100~nm in lateral size, often forming interconnected polycrystalline 2D domains separated by grain boundaries (e.g., Figure~\ref{fig:interconnected}), although sparsely distributed crystallites are also observed (see Supplementary Figure~\ref{fig:FeI2_size} for FeI$_2$ crystallite size and spatial distributions). Previously, we suggested that the limited size of graphene-confined CuI crystallites results from strain associated with the near-commensurate ($\sqrt{3}\times\sqrt{3}$)$R30^\circ$ relationship between the CuI and graphene lattices~\cite{mustonen_toward_2022}. However, similar size limitations are observed here for metal iodides with substantially different lattice parameters, suggesting that the underlying mechanism is not specific to CuI. Crystallites larger than approximately 10--20~nm almost invariably contain nanometer-scale pores, as is visible in the atomically resolved panel in Figure~\ref{fig:STEM}A. Similar pores have been observed in manually stacked graphene/metal iodide heterostructures~\cite{wang_atomic_2026}, suggesting that pore formation is a general characteristic of graphene-confined metal iodides. We suspect this behavior results from competition between elastic strain associated with the lattice mismatch and the stabilizing interaction provided by graphene encapsulation.

Finally, the graphene-confined metal iodides exhibit markedly different stabilities under electron irradiation. In CuI, the most stable compound, vacancy-type defects rarely form under 60 keV electron irradiation and tend to heal rapidly upon continued exposure. In contrast, BiI$_3$ is considerably less stable and gradually decomposes under the electron beam into elemental iodine and a puckered $\alpha$-Bi(110) bilayer, as shown in Figure~\ref{fig:supplement_2DBi}. The latter apparently corresponds to the 2D Bi phase recently synthesized under high pressure in vdW confinement~\cite{zhao_realization_2025}. This instability limits the spectroscopic characterization of BiI$_3$, as the low excitation cross section of the Bi core-loss edge requires electron doses far exceeding what the crystal can withstand. Consequently, the Bi EELS spectrum shown in Figure~\ref{fig:STEM} was acquired from a 2D bismuth crystal formed during irradiation rather than from pristine BiI$_3$. The transition-metal diiodides exhibit somewhat lower stability than CuI, with individual metal vacancies forming frequently, as illustrated for MnI$_2$ in Figure~\ref{fig:STEM}D. These vacancies, however, heal rapidly and rarely develop into larger defects.
\begin{table}[b!]
\centering
\caption{\textbf{Experimental and DFT lattice parameters of 2D metal iodides~\cite{haastrup_computational_2018}.}}
\label{tab:MIx_lattice_constant}
\begin{threeparttable}
\centering
\begin{tabular}{ccc}
\headrow
Compound &
\shortstack{DFT lattice constant (\AA)} &
\shortstack{Exp. lattice constant (\AA)} \\

CuI     & 4.177 & 4.20 $\pm$ 0.02 \\
AgI     & 4.575 & 4.56 $\pm$ 0.01 \\
NiI$_2$ & 3.970 & 3.89 $\pm$ 0.05 \\
CoI$_2$ & 3.885 & 3.98 $\pm$ 0.01 \\
FeI$_2$ & 4.037 & 4.05 $\pm$ 0.09 \\
MnI$_2$ & 4.166 & 4.22 $\pm$ 0.02 \\
CrI$_3$ & 7.008 & 6.90 $\pm$ 0.04 \\
BiI$_3$ & 7.832 & 7.67 $\pm$ 0.09 \\
\hline
\end{tabular}
\end{threeparttable}
\end{table}
\newpage
\subsection{X-ray absorption spectroscopy}

\begin{figure}[b!]
    \centering
    \includegraphics[width=1\linewidth]{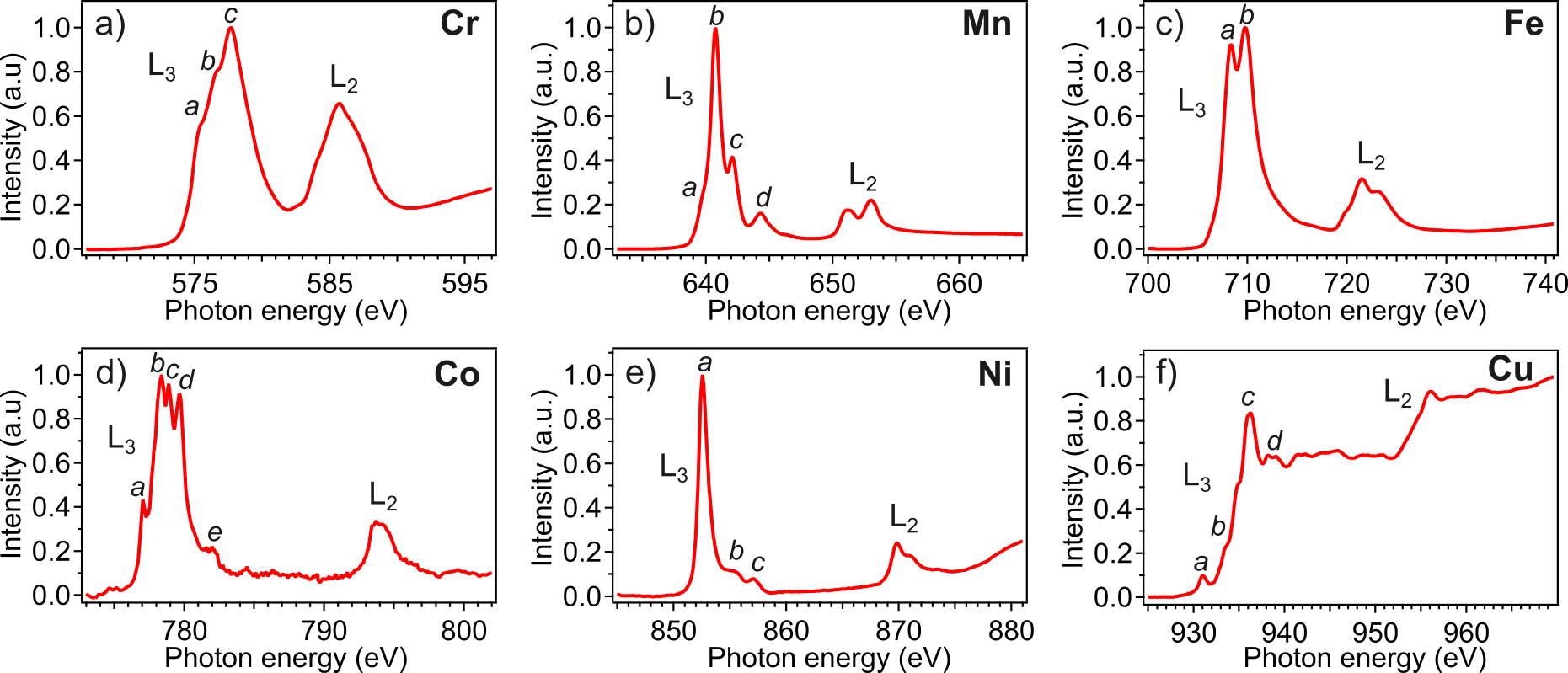}
    \caption{\textbf{XANES spectra of graphene-confined metal iodides.}
    Experimental L$_{2,3}$-edge spectra of the 3$d$ transition metals
    in (a) CrI$_3$, (b) MnI$_2$, (c) FeI$_2$, (d) CoI$_2$,
    (e) NiI$_2$, and (f) CuI.}
    \label{fig:XANES}
\end{figure}

To complement the atomic-scale structural and chemical characterization by STEM-HAADF and EELS, we further investigated the 3$d$ transition-metal iodides by high-resolution X-ray absorption near-edge structure (XANES) spectroscopy. The spectra were collected from sample areas spanning hundreds of micrometers, providing information about the oxidation states and local coordination environments of the absorbing atoms on a macroscopic scale. The transition-metal L$_{2,3}$-edge spectra (Figure~\ref{fig:XANES}) exhibit characteristic multiplet structures arising from interactions between the 2$p$ core hole and 3$d$ electrons, further modified by crystal-field and charge-transfer effects. Detailed assignments of the spectral features are provided in the Supplementary Material.

The Cr L$_{2,3}$-edge spectrum of CrI$_3$-rGO (Figure~\ref{fig:XANES}a) exhibits three distinct features at 575.4, 576.6, and 577.6 eV. The first two agree well with the main L$_3$-edge peaks reported for pristine CrI$_3$~\cite{Shao2021,Pathiraja2025,Caha2025}, consistent with Cr$^{3+}$ ions in octahedral iodide coordination. The higher-energy feature, however, may originate from Cr-containing impurities or degradation products, such as Cr$_2$O$_3$ or Cr(OH)$_3$~\cite{Caha2025,Wang_Alrehaily2017}. The Mn L$_{2,3}$-edge spectrum (Figure~\ref{fig:XANES}b) exhibits a narrow L$_3$ maximum at approximately 640.8 eV and a multiplet structure characteristic of high-spin Mn$^{2+}$ ~\cite{Cramer1991,Nemrava2017,Garvie1994,Mellin2023}, as expected for MnI$_2$. In contrast, the Fe L$_{2,3}$-edge spectrum (Figure~\ref{fig:XANES}c) exhibits spectral contributions consistent with both Fe$^{2+}$ and Fe$^{3+}$. The peak at 709.8 eV is characteristic of octahedrally coordinated Fe$^{3+}$ in hematite and is particularly prominent near the sample surface (Supplementary Material, Figure~\ref{fig:FeXANES-Supp}), whereas the strong lower-energy component at 708.3 eV is consistent with Fe$^{2+}$ occupying octahedral sites ~\cite{Sassi2017,Brown2017} in the FeI$_2$ lattice. The Co L$_{2,3}$-edge spectrum (Figure~\ref{fig:XANES}d) exhibits a well-resolved multiplet structure characteristic of octahedrally coordinated Co$^{2+}$~\cite{Singh2009}. Although similar features are also observed in CoO, the relative multiplet intensities and the shape of the L$_2$ edge are more consistent with those reported for cobalt dihalides~\cite{WangLiu2017}. Similarly, the Ni L$_{2,3}$-edge spectrum (Figure~\ref{fig:XANES}e) shows a main absorption peak at 852.6 eV, accompanied by higher-energy satellite features, in good agreement with previously reported spectra of NiI$_2$~\cite{Occhialini2024,vanDerLaan1986,Tseng2025}. Finally, the Cu L$_{2,3}$-edge spectrum (Figure~\ref{fig:XANES}f) exhibits a main absorption maximum at 936.2 eV, accompanied by characteristic fine-structure features, typical for CuI ~\cite{mustonen_toward_2022,Generalov2011,Hayakawa2021}. 

\subsection{Raman spectroscopy}
\begin{figure}[!t]
    \centering
    \includegraphics[width=0.34\linewidth]{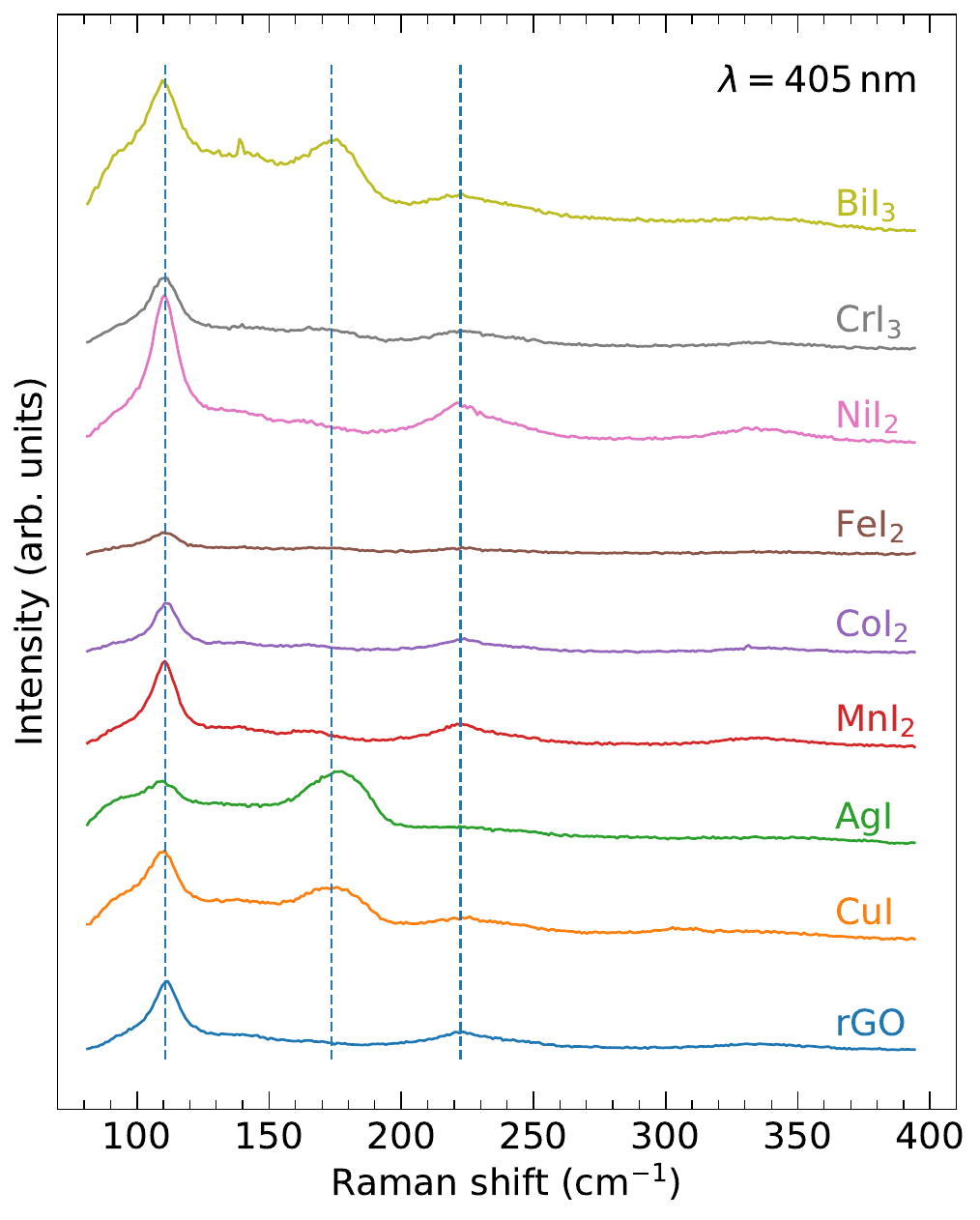}
    \includegraphics[width=0.34\linewidth]{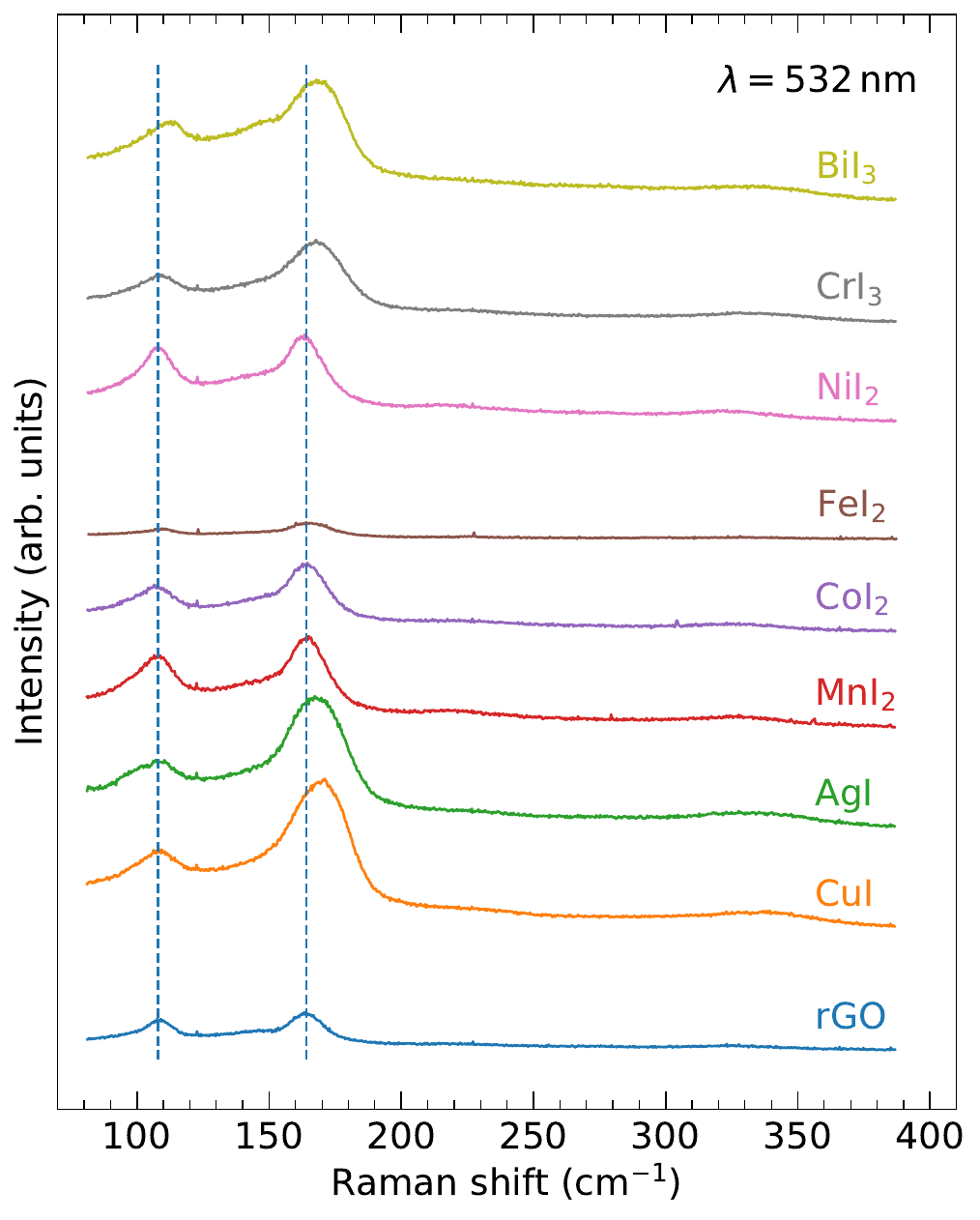}
    \caption{\textbf{Raman spectra of graphene-confined 2D metal iodides.}
    Spectra acquired from the metal iodide samples and HI-reduced
    rGO reference at excitation wavelengths of $\lambda=405$\,nm
    (left) and $\lambda=532$\,nm (right).
    Intensities are normalized to acquisition time and laser power,
    and the spectra are vertically offset for clarity.
    Vertical dashed lines facilitate comparison of the Raman peak positions.}
    \label{fig:raman}
\end{figure}

We further investigated the vibrational properties of the graphene-confined metal iodides by Raman spectroscopy. As the synthesized compounds belong to three different crystallographic structure types, characteristic Raman signatures might be expected for each structure and material. Figure~\ref{fig:raman} shows the Raman spectra of the MI$_x$-rGO samples at excitation wavelengths of $\lambda=405$~nm (left) and $\lambda=532$~nm (right), together with a reference rGO sample prepared by HI reduction of pristine GO. Overall, the spectra are remarkably similar, particularly at 532 nm excitation, where only small variations are observed between the different compounds. The Raman feature near 170~cm$^{-1}$ is shifted to higher wavenumbers in the monoiodides and triiodides compared with rGO and the diiodides. More pronounced differences are observed at 405 nm excitation, where this feature is clearly visible in CuI, AgI, and BiI$_3$, but considerably weaker in the diiodides, CrI$_3$, and the rGO reference.

Supporting these observations, DFT calculations of the
$\Gamma$-point phonon modes of the bare MI$_x$ structures
predict relatively small variations in the frequencies of
the Raman-active $E_{\mathrm{g}}$ and $A_{\mathrm{1g}}$ modes
(Table~\ref{tab:MI2_phonons} and ~\ref{tab:BiI3_CrI3_phonons}), with the exception of the
$A_{\mathrm{1g}}$ modes of CuI and AgI
(Table~\ref{tab:CuI_AgI_phonons}). However, these calculations do not account for graphene encapsulation, which may further modify the vibrational properties of the confined crystals.

Although the observed frequencies are generally consistent with Raman spectra reported for pristine metal iodides~\cite{Zhuo2019}, similar features are also present in the HI-reduced rGO reference. We therefore suspect that a substantial part of the Raman signal originates from iodine-containing species formed during the reduction of GO. In particular, polyiodide species such as I$_3^-$ and I$_5^-$ are known to exhibit Raman modes in the same low-frequency region~\cite{Yoshida2016}. The observed spectra may thus contain substantial contributions from iodine-related vibrations, in addition to the intrinsic Raman modes of the confined metal iodides predicted by DFT.
This agrees with previous experimental work~\cite{Chen2025}, where the 112 cm$^{-1}$ Raman mode of AgI in contact with graphene disappeared after iodine vapor exposure due to the stronger Raman signals of I$_3^-$ and I$_5^-$. Such iodine residues are also observed in STEM images of MI$_x$-rGO samples (Figure~\ref{fig:chains}).

\begin{table}[!t]
\centering
\caption{\textbf{DFT-calculated zone-center phonon frequencies of 2D CuI and AgI.} Frequencies are in cm$^{-1}$ for unencapsulated monolayers. The $E_{\mathrm{g}}$ and $A_{\mathrm{1g}}$ modes are Raman-active. Space group P$\bar{3}$m1 (No.~164), point group $D_{3d}$.}
\label{tab:CuI_AgI_phonons}
\begin{tabular}{ccccccc}
\headrow
Compound & $E_{\mathrm{g}}$ & $E_{\mathrm{u}}$ &
$A_{\mathrm{1g}}$ & $E_{\mathrm{g}}$ &
$A_{\mathrm{1g}}$ & $A_{\mathrm{2u}}$ \\
CuI & 25.9 & 76.3 & 95.3 & 106.3 & 144.7 & 164.2 \\
AgI & 26.0 & 68.1 & 72.9 & 92.4 & 108.4 & 118.7 \\
\hline
\end{tabular}
\end{table}

\begin{table}[!t]
\centering
\caption{\textbf{DFT-calculated zone-center phonon frequencies of 2D MI$_2$ compounds.} Frequencies are in cm$^{-1}$ for unencapsulated monolayers. The $E_{\mathrm{g}}$ and $A_{\mathrm{1g}}$ modes are Raman-active. Space group P$\bar{3}$m1 (No.~164), point group $D_{3d}$.}
\label{tab:MI2_phonons}
\begin{tabular}{ccccc}
\headrow
Compound & $E_{\mathrm{g}}$ & $A_{\mathrm{1g}}$ &
$E_{\mathrm{u}}$ & $A_{\mathrm{2u}}$ \\
NiI$_2$ & 64.4 & 109.6 & 170.1 & 194.1 \\
CoI$_2$ & 60.5 & 106.2 & 144.9 & 148.2 \\
FeI$_2$ & 61.7 & 111.5 & 121.7 & 180.6 \\
MnI$_2$ & 56.2 & 103.1 & 112.1 & 184.8 \\
\hline
\end{tabular}
\end{table}

\begin{table}[!t]
\centering
\caption{\textbf{DFT-calculated zone-center Raman-active phonon frequencies
of 2D BiI$_3$ and CrI$_3$.} Frequencies are given in cm$^{-1}$
for the unencapsulated monolayers.  Space group P$\bar{3}$1m (No.~162), point group $D_{3d}$.}
\label{tab:BiI3_CrI3_phonons}
\begin{tabular}{ccccccc}
\headrow
Compound & $E_{\mathrm{g}}$ & $A_{\mathrm{1g}}$ & $E_{\mathrm{g}}$ &
$E_{\mathrm{g}}$ & $A_{\mathrm{1g}}$ &
$E_{\mathrm{g}}$  \\
BiI$_3$ & 25.7 & 36.8 & 51.1 & 84.6 & 98.1 & 108.5 \\
CrI$_3$ & 48.0 & 76.0 & 96.0 & 100.0 & 120.0 & 225.0  \\
\hline
\end{tabular}
\end{table}
\newpage
\section{Electronic structure calculations}
\begin{figure}[!t]
    \centering
    \includegraphics[width=0.85\linewidth]{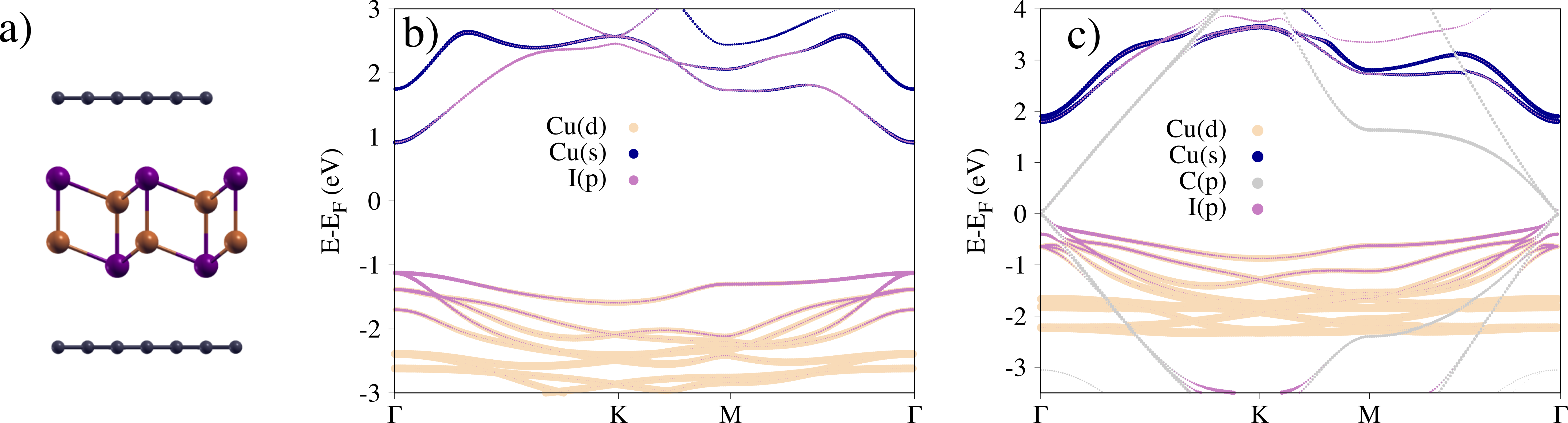}
    \caption{\textbf{Electronic structure of graphene-confined CuI.} Side view of the crystalline structure of a CuI monolayer encapsulated in Bernal-stacked bilayer graphene (a). Orbital-resolved electronic band structures of pristine (b) and graphene-encapsulated (c) single-layer CuI.}
    \label{fig:DFT_CuI}
\end{figure}

Having established the atomic structures and chemical
states of the synthesized metal iodides, we next
investigated their electronic interactions with
the surrounding graphene using DFT. The calculated electronic structures suggest that graphene encapsulation largely preserves the characteristic electronic properties of both the metal iodide layers and graphene, while their mutual interaction depends on the particular compound. Figure~\ref{fig:DFT_CuI} compares the electronic band structures of pristine and graphene-encapsulated 2D CuI. In the encapsulated system (Figure~\ref{fig:DFT_CuI}c), the relatively flat Cu-derived $d$ bands remain largely preserved, while the graphene-derived bands retain their characteristic linear dispersion near the Fermi level. The Dirac point is mapped to the Brillouin zone center due to band folding in the chosen supercell. The semiconducting character of pristine 2D CuI, with a band gap of approximately 2~eV, is also largely preserved. Nevertheless, the calculated band structure indicates interactions between the electronic states of CuI and graphene, particularly in the energy range occupied by the Cu $d$ states. The graphene-derived states near the Fermi level may also contribute to electrical transport in the heterostructure, as discussed in Section~\ref{sec:transport}.

\begin{figure}[!t]
    \centering
    \includegraphics[width=0.85\linewidth]{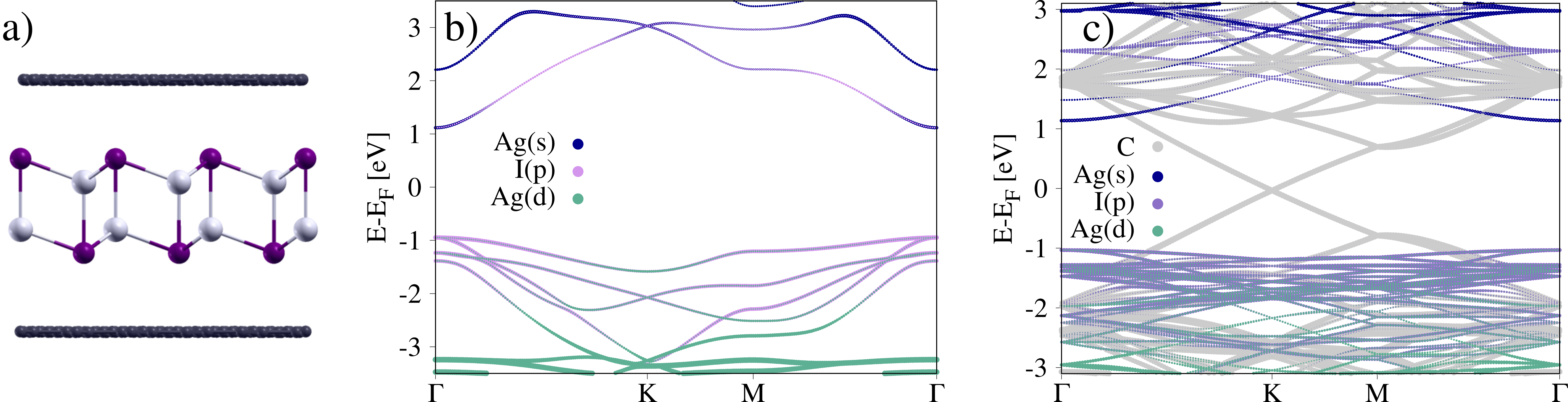}
    \caption{\textbf{Electronic structure of graphene-confined AgI.} Side view of the crystalline structure of an AgI monolayer encapsulated in bilayer graphene (a). Orbital-resolved electronic band structures of pristine (b) and graphene-encapsulated (c) single-layer AgI.}
    \label{fig:DFT_AgI}
\end{figure}

In contrast, the larger in-plane lattice parameter of 2D AgI (4.56~$\pm$~0.01~\AA) results in a greater lattice mismatch with graphene, accompanied by a weaker interlayer interaction in the calculated structure. Accordingly, the electronic band structure of encapsulated AgI (Figure~\ref{fig:DFT_AgI}c) exhibits considerably less pronounced hybridization with graphene. The additional bands appearing in the calculated structure are associated with the constrained lattice matching required by the computational model, which complicates their interpretation. Nevertheless, these results suggest that graphene-confined metal iodides can influence the electronic properties of the surrounding graphene, with the extent of these effects depending on the particular compound.

\begin{figure}[!b]
    \centering
    \includegraphics[width=0.44\linewidth]{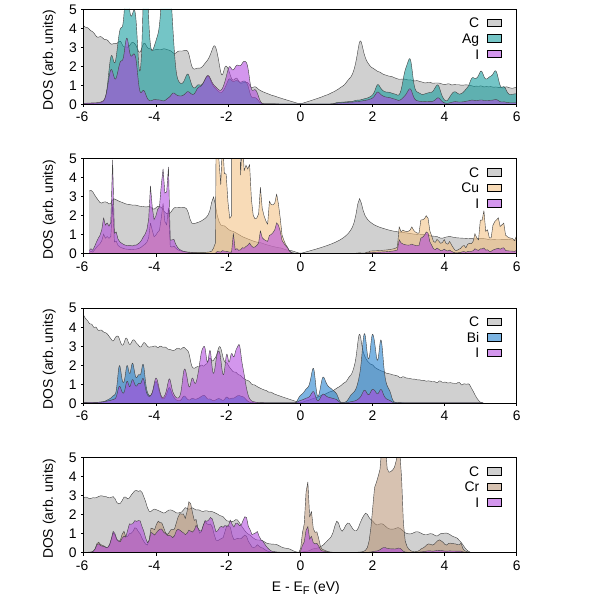}
    \includegraphics[width=0.44\linewidth]{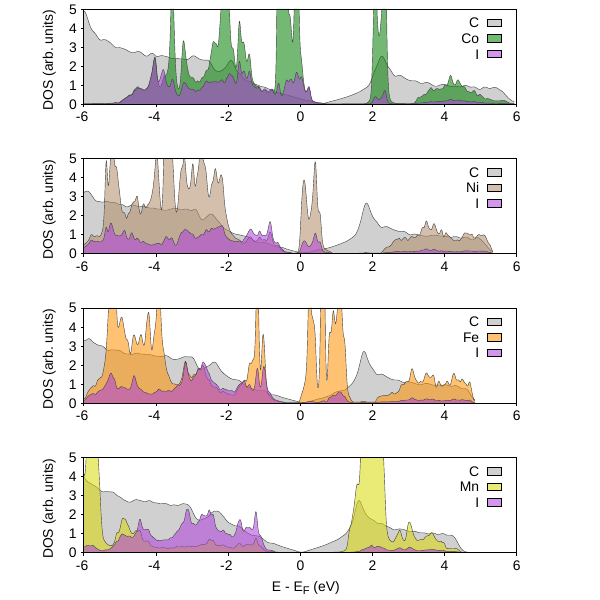}
    \caption{\textbf{Projected electronic density of states of graphene-confined metal iodides.} Atom-projected DOS of monolayer metal iodides encapsulated between graphene sheets, showing (left, top to bottom) AgI, CuI, BiI$_3$, and CrI$_3$, and (right, top to bottom) CoI$_2$, NiI$_2$, FeI$_2$, and MnI$_2$. Energies are referenced to the Fermi level, and the graphene contribution is multiplied by a factor of 10 for clarity.}
    \label{fig:pDOS}
\end{figure}

To investigate the electronic properties of the graphene-confined metal iodides, we calculated the projected density of states (pDOS) for heterostructures consisting of a single MI$_x$ layer encapsulated between two graphene sheets. The results, obtained using a periodic supercell approach, are summarized in Figure~\ref{fig:pDOS}. For most compounds, the graphene contribution retains a DOS minimum close to the Fermi level, while the metal iodides exhibit markedly different electronic structures. In CuI, AgI, BiI$_3$, and MnI$_2$, the metal iodide states contribute little spectral weight at the Fermi level. In contrast, CoI$_2$ exhibits metal-derived states extending to the Fermi level, while NiI$_2$ and FeI$_2$ have substantial electronic states in its immediate vicinity. CrI$_3$ also exhibits a narrow feature just above the Fermi level. These differences suggest that the confined metal iodides can modify the electronic properties of the surrounding graphene. Electrical transport measurements reveal a substantial increase in conductance for all investigated metal iodide-containing rGO films compared with pristine rGO (see Section~\ref{sec:transport}). However, the extent to which this enhancement originates from electronic interactions between the confined crystals and graphene remains to be investigated.

\section{Electrical transport}
\label{sec:transport}
\begin{figure}[!t]
\centering
\includegraphics[width=1.00\textwidth]{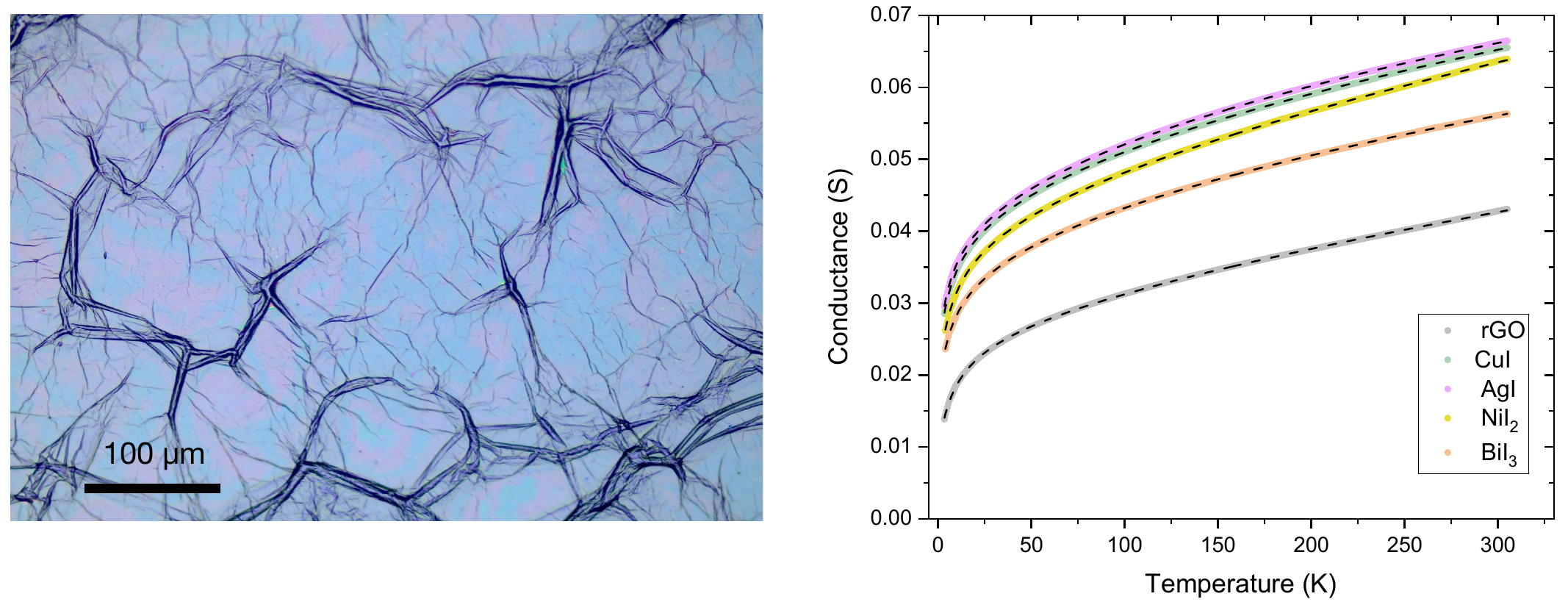}
\caption{\textbf{rGO network and temperature-dependent electrical conductance.} (Left) Optical image of an rGO film consisting of overlapping graphene flakes forming a percolating network. (Right) Temperature-dependent conductance of rGO films containing CuI, AgI, NiI$_2$, and BiI$_3$, compared with the rGO reference. Dashed lines represent fits to Eq.~\ref{Eq:GT}.}
\label{fig:transport}
\end{figure}

To investigate how the incorporation of confined
metal iodides affects macroscopic electrical transport,
we prepared continuous films of overlapping rGO flakes
containing the different 2D compounds. The films were fabricated by depositing aqueous GO suspensions onto Si/SiO$_2$ chips, followed by the addition of metal salt precursors and subsequent reduction with hydroiodic acid. The resulting samples were characterized by four-probe electrical measurements. Figure~\ref{fig:transport} shows an optical image of a representative rGO network (left), together with the temperature-dependent sheet conductance of the different samples (right).

All metal iodide-containing films exhibit higher conductance than the rGO reference throughout the measured temperature range, with an increase of approximately 30--55\% at room temperature. Nevertheless, the conductance curves display similar temperature dependence, suggesting that charge transport remains predominantly governed by the percolating rGO network. The enhanced conductance may originate from changes in the electronic properties of graphene or from modified inter-flake coupling and network morphology introduced during synthesis.

The temperature dependence of electrical transport in networks of low-dimensional materials is commonly described by fluctuation-assisted tunneling (FAT) between conducting regions separated by small barriers \cite{Xie2009}. For rGO networks consisting of overlapping flakes with irregular interflake contacts, we employ a modified model combining a power-law contribution with fluctuation-assisted tunneling, representing parallel transport pathways:
\begin{equation}
G(T) = G_0 T^\alpha + G_1\exp[-T_{\rm b}/(T_{\rm s}+T)],
\label{Eq:GT}
\end{equation}
where $G_0$ and $G_1$ are prefactors, $\alpha$ is the exponent of the power-law contribution, and $T_{\rm b}$ characterizes the tunneling barrier strength. The parameter $T_{\rm s}$ defines the temperature scale below which the tunneling contribution approaches the elastic tunneling limit. The model describes the experimental conductance curves well, with fitting parameters summarized in Table~\ref{tab:mFIT}. Importamtly, the characteristic energy of the potential barrier $k_{\rm B}T_{\rm b}$ is systematically lower for the films containing metal iodides-(0.12--0.27~meV) than for the rGO reference (0.40~meV). This trend together with significantly enhanced DOS in graphene confined metal iodides (see Figure~\ref{fig:pDOS}) suggest the charge transfer between graphene and crystals of metal iodides which might be responsible for the strong increase in the electrical transport in the rGO networks. 

\begin{table}[!t]
\centering
\caption{\textbf{Fitting parameters of the modified FAT model.}
Parameters obtained from fits to temperature-dependent sheet
conductance measurements of metal iodide-containing rGO films
and the rGO reference.}
\label{tab:mFIT}
\begin{threeparttable}
\centering
\begin{tabular}{lccccc}
\headrow
Sample &
$G_0$ (S K$^{-\alpha}$) &
$\alpha$ &
$G_1$ (S) &
$k_{\rm B}T_{\rm b}$ (meV) &
$T_{\rm s}$ (K) \\

CuI       & 0.00158  & 0.524 & 0.0340 & 0.190 & 4.25 \\
AgI       & 0.00261  & 0.456 & 0.0312 & 0.123 & 2.89 \\
BiI$_3$   & 0.00148  & 0.519 & 0.0276 & 0.200 & 4.84 \\
NiI$_2$   & 0.00079  & 0.634 & 0.0345 & 0.266 & 4.91 \\
rGO       & 0.000396 & 0.690 & 0.0227 & 0.404 & 5.03 \\
\hline
\end{tabular}
\end{threeparttable}
\end{table}

\clearpage

\section{Discussion}

The results presented here demonstrate that SinGO provides a general low-temperature route for synthesizing graphene-confined 2D metal iodides with different compositions and crystal structures. Unlike approaches relying on the assembly of separately synthesized materials, SinGO produces the 2D crystals directly within the graphene enclosure, combining their synthesis and encapsulation in a single wet-chemical process. The graphene layers thus provide both the confined reaction environment and the stabilization necessary for preserving the resulting structures. Particularly noteworthy is that the same general synthesis approach produces monoiodides, diiodides, and triiodides with substantially different structural and chemical properties, suggesting that its applicability extends beyond individual material systems.

The stabilizing role of graphene confinement is particularly evident from the electron microscopy experiments, where crystalline metal iodides are observed almost exclusively between overlapping graphene layers, while unencapsulated AgI crystals exhibit pronounced electron-beam sensitivity (Figure~\ref{fig:supplement_AgIdecomposing}). The combination of atomic-resolution STEM-EELS and macroscopic XANES measurements further supports the structural and chemical identification of the synthesized materials. While graphene confinement enables the formation and stabilization of these crystals, our observations suggest that it may also impose limitations on their growth. Despite their different lattice parameters and bonding characteristics, the confined crystals exhibit similar limitations in lateral size and frequently contain nanometer-scale pores (see Figure~\ref{fig:STEM}A, right panel). This suggests that their growth may be governed by more general properties of the confined environment, potentially involving competition between elastic strain and the stabilizing interaction with graphene. However, the respective roles of interlayer contraction, reaction kinetics, and graphene–crystal interactions in determining nucleation and growth remain to be established. Understanding these effects could provide a means to improve control over the size and structural quality of the synthesized crystals.

The calculated electronic structures reveal that the interaction between graphene and the confined metal iodides varies considerably between compounds, while the characteristic electronic properties of both constituents are largely preserved. In most cases, the electronic states near the Fermi level are dominated by graphene, although certain metal iodides also contribute states in this energy range. The electrical transport measurements reveal significantly enhanced conductance in the MI$_x$-rGO heterostructures compared with the rGO reference, while the similar temperature dependence suggests that charge transport remains predominantly governed by the percolating graphene network. The experimental conductance curves are well described by a model combining power-law and fluctuation-assisted tunneling contributions in  Eq.~\ref{Eq:GT}. The model promoting two parallel pathways for charge transport in rGO networks has recently become an independent research topic under systematic investigation and will be discussed in a sparate work.

More broadly, SinGO opens possibilities for synthesizing and investigating 2D materials whose chemical or structural instability makes them difficult to access by conventional methods. Particularly interesting are the transition-metal iodides, several of which are predicted to exhibit magnetic ordering in the monolayer limit~\cite{Mounet2018,haastrup_computational_2018}. Their direct synthesis within graphene heterostructures could provide opportunities to investigate the interplay between low-dimensional magnetism and the surrounding carbon layers. An important next step will be to improve control over crystal nucleation, lateral growth, and coverage, allowing larger and more structurally uniform domains to be produced. Combined with electrical contacts to individual confined crystals, such developments could enable direct investigation of their intrinsic electronic and magnetic properties, which remain difficult to distinguish from those of the surrounding rGO network in the present experiments.

\section{Conclusion}

The synthesis of eight graphene-confined 2D metal iodides demonstrates that SinGO provides a general method for forming diverse metal-iodide-graphene heterostructures without high-temperature processing. Atomic-resolution STEM establishes their distinct crystal structures, while EELS and XANES provide complementary chemical characterization. Importantly, these confined crystals form directly during the reduction of graphene oxide, combining synthesis and encapsulation in a single wet-chemical process without the need for separate layer assembly. The versatility demonstrated across the metal iodide family suggests that extending the precursor chemistry could open a route to a much broader range of chemically sensitive or metastable 2D materials, synthesized and stabilized directly within protective graphene environments.
\clearpage
\section{Materials and Methods}

\subsection{Synthesis of graphene-confined metal iodides}

The synthesis of graphene-confined 2D MI$_x$ compounds was carried out using a wet-chemical process. First, 10~mL of an aqueous graphene oxide (GO) dispersion containing flakes with an average lateral size of 50~$\mu$m, at a concentration of 1.5~mg~mL$^{-1}$, was vacuum-filtered through a polycarbonate membrane. Subsequently, aqueous solutions containing 10~mg of the respective metal salt precursor dissolved in 2~mL of water, cooled to 0~$^\circ$C to slow down the reactions, were added to the deposited GO layers. The precursors were CuCl$_2$ (CuI), AgNO$_3$ (AgI), CoCl$_2$ (CoI$_2$), NiCl$_2$ (NiI$_2$), FeCl$_3$ (FeI$_2$), MnCl$_2$ (MnI$_2$), BiCl$_3$ (BiI$_3$), and CrCl$_3$ (CrI$_3$). Finally, while keeping the system cold, 3~mL of a mixture of trifluoroacetic acid (99\%) and hydroiodic acid (57\%) in 1:1 volume ratio was filtered through the deposited layers, followed by rinsing with ethanol. In the case of FeI$_2$, Fe$^{3+}$ supplied by the FeCl$_3$ precursor is expected to be reduced to Fe$^{2+}$ by iodide during the HI treatment.

For electrical transport measurements, Si/SiO$_2$ wafers were pre-cut into $0.5 \times 0.5$~cm$^2$ sections, which remained connected during deposition of an aqueous GO suspension. After drying to form a continuous GO film (see Figure~\ref{fig:transport}, left), the individual chips were separated and treated with the respective metal salt precursors listed above. Finally, the GO-coated chips containing the different precursors were placed in a closed container and exposed to HI vapor for 10~min.

A related method for depositing graphene-based 2D heterostructures on substrates is described in European patent application EP~24195344.7, published as EP~4699979~A1~\cite{SkakalovaPatent2026}.

\subsection{Scanning transmission electron microscopy}

Scanning transmission electron microscopy experiments were primarily conducted using an aberration-corrected Nion UltraSTEM 100 microscope in Vienna, Austria, operated at an acceleration voltage of 60 kV under ultrahigh vacuum conditions (base pressure $\sim10^{-10}$ mbar). High-angle annular dark-field (HAADF) images were acquired with a detector collection semi-angle of 80--300 mrad. Electron energy-loss spectroscopy (EELS) measurements were performed using an in-house assembled spectrometer consisting of a Gatan PEELS 666 spectrometer coupled to an Andor iXon 897 electron-multiplying charge-coupled device camera, using an energy dispersion of 0.5 eV/pixel. Owing to the high energy of the Bi $M_{4,5}$ edge, which was not accessible with the Vienna instrumentation, the BiI$_3$ EELS measurements were instead carried out using a probe-corrected Nion UltraSTEM 200 microscope in Orsay, France. The instrument was operated with a probe size of approximately 0.07 nm, a probe convergence semi-angle of 35 mrad, and a HAADF detector minimum collection semi-angle of 75 mrad. EELS spectra were recorded using a modified Gatan Enfina spectrometer equipped with a MerlinEM direct electron detector (Quantum Detectors), providing high detective quantum efficiency~\cite{tence_electron_2020}, with a collection semi-angle of 35 mrad.

The in-plane lattice constants were determined using nanobeam electron diffraction (NBED) or Fourier analysis of STEM-HAADF image stacks. NBED patterns were acquired using nearly parallel beam illumination with a probe size of approximately 5~nm. For each measurement, 100 diffraction patterns were collected with an exposure time of 100~ms each and fitted independently. For STEM-HAADF analysis, stacks of typically 100 images were acquired, and their fast Fourier transforms (FFTs) were summed in groups of ten, yielding ten independently analyzed FFTs per stack. In both methods, elliptical fits to the second-order graphene reflections were used to account for geometric distortions and calibrate the reciprocal-space scale using the graphene lattice constant of 2.46~\AA. The corresponding metal iodide reflections were then fitted using the same procedure. The lattice constants reported in Table~\ref{tab:MIx_lattice_constant} represent the mean of the independently fitted values, with the reported errors corresponding to their standard deviation, reflecting the measurement-to-measurement variability.


\subsection{X-ray absorption spectroscopy}

Soft X-ray absorption near-edge structure (XANES) spectroscopy of CoI$_2$-rGO, NiI$_2$-rGO, and CuI-rGO was performed at the CNR Beamline for Advanced diCHroism (BACH) at the Elettra synchrotron facility (Trieste, Italy), providing tunable X-ray energies in the range of 35--1650~eV. The Co, Ni, and Cu L$_{2,3}$-edge spectra were acquired in total electron yield (TEY) mode by measuring the sample drain current, with an energy resolution of $\Delta E \approx 0.2$~eV. The spectra were normalized to the incident photon flux, determined from the photoelectric current measured at the final beamline mirror. The photon energy scale was calibrated by X-ray photoelectron spectroscopy (XPS), using the measured kinetic energy of Au 4$f$ photoelectrons from a gold reference foil. Linearly polarized X-rays were used, with a beam size of approximately $300 \times 200$~$\mu$m$^2$ on the sample. The samples were mounted on conductive carbon adhesive tape and subsequently Kapton adhesive tape was used to mechanically exfoliate the uppermost layers before insertion into the vacuum chamber. The spectra were measured at room temperature.

The XANES spectra of CrI$_3$-rGO, MnI$_2$-rGO, and FeI$_2$-rGO were acquired at the I10-1 absorption branch of the Beamline for Advanced Dichroism Experiments (BLADE) at Diamond Light Source (Oxfordshire, UK), using the electromagnet end station equipped with a Janis cryostat. The Cr, Mn, and Fe L$_{2,3}$-edge spectra were measured at 20~K under an applied magnetic field of 1.5~T, directed along the X-ray beam. Measurements were performed in TEY mode by recording the sample drain current, while fluorescence yield (FY) spectra were collected using a photodiode. Right- and left-circularly polarized X-rays ($C^+$ and $C^-$) were used, and the spectra were normalized to the incident photon flux. The XANES spectra presented in this work correspond to the average of the $C^+$ and $C^-$ measurements.

\subsection{Raman spectroscopy}

Raman measurements were performed in backscattering geometry using HORIBA LabRAM HR Evolution and LabRAM Odyssey spectrometers, equipped with an 1800 lines/mm grating and a 100$\times$ long-working-distance objective (numerical aperture [NA] = 0.8). The laser power at the sample was approximately 40~$\mu$W for $\lambda=532$~nm and 120~$\mu$W for $\lambda=405$~nm excitation. The Raman shift was calibrated using neon emission lines for 532~nm excitation, and the laser line together with the Raman mode of a silicon reference for 405~nm excitation.

\subsection{Electronic structure calculations}

Electronic structure calculations were performed using density functional theory (DFT) as implemented in the \textsc{Quantum ESPRESSO} package~\cite{Giannozzi2017}. The generalized gradient approximation (GGA) with the Perdew-Burke-Ernzerhof (PBE) exchange-correlation functional~\cite{Perdew1996:PRL} was employed, together with the semiempirical dispersion correction of Grimme~\cite{Grimme2006:JCC}. Graphene-confined heterostructures were modeled using commensurate supercells, applying strain to the graphene layer to minimize perturbations to the metal iodides. Structural relaxations of the atomic positions within the supercells were carried out using the Broyden--Fletcher--Goldfarb--Shanno (BFGS) quasi-Newton algorithm~\cite{Fletcher1987}.
Projector augmented-wave (PAW) pseudopotentials~\cite{Bloechl1994:PRB} including spin-orbit coupling were used throughout, except for the electronic structure calculations shown in Figures~\ref{fig:DFT_CuI} and~\ref{fig:DFT_AgI}, which employed the scalar-relativistic approximation. The wavefunction and charge-density kinetic energy cutoffs were, respectively, $60/540$~Ry for AgI, $63/599$~Ry for CuI, $60/540$~Ry for BiI$_3$, $46/244$~Ry for MnI$_2$, $48/455$~Ry for CrI$_3$, $64/782$~Ry for FeI$_2$, $60/450$~Ry for CoI$_2$, and $42/236$~Ry for NiI$_2$. For the magnetic transition-metal compounds, ferromagnetic spin configurations were assumed, and on-site Coulomb interactions on the $3d$ orbitals were treated using the Hubbard $U$ correction~\cite{Dudarev1998:PRB} with $U$ values of $4.0$, $1.0$, $2.0$, $3.0$, and $3.4$~eV for Mn, Cr, Fe, Co, and Ni, respectively. The resulting strain values in the heterostructures were $2.1\%$, $3.1\%$, $0.5\%$, $1.5\%$, and $5.8\%$ for the Co, Ni, Fe, Mn, and Cr systems, respectively. Total energies were converged to within $10^{-9}$~Ry, and atomic forces were relaxed below $10^{-4}$~Ry/Bohr.

\subsection{Electrical transport measurements}

Electrical transport measurements were performed using a Physical Property Measurement System (PPMS, Quantum Design) over a temperature range of 4--300~K. All samples were prepared using the same GO deposition and HI-reduction procedures, differing only in the metal salt precursors used, to ensure comparable preparation conditions. Electrical characterization was carried out using a four-probe measurement method to minimize the influence of contact and lead resistances. During the measurements, a constant current of 1~$\mu$A was applied through the two outer contacts, with its polarity periodically reversed. The resulting voltage drop was measured between the two inner contacts. Reversing the current polarity allowed the electrical response to be measured in both directions, reducing the influence of offset voltages and thermoelectric contributions.
\newpage

\section*{Acknowledgements}

VS acknowledges support from the Ministry of Education, Research, Development and Youth of the Slovak Republic through VEGA grant No.~1/0104/25. JMi, SS, MG and VS thank the Johannes Amos Comenius Programme for Excellent Research through project QM4ST (CZ.02.01.01/00/22\_008/0004572). 
VS and PKo acknowledge support from projects CAMO V2 (101224398, EDF-2024-LS-DA-SME-NT) and GPH-lub (APVV-25-0739). KM acknowledges funding from the Austrian Science Fund (FWF) through grants P35912, PAT2231525, and PAT1549126, as well as from OeAD through grant SK09/2024. 
ML acknowledges funding from the European Union's Horizon Europe research and innovation programme under Marie Skłodowska-Curie grant agreement No.~101210084. 
MK acknowledges support from the Interdisciplinary Centre for Mathematical and Computational Modelling at the University of Warsaw (ICM UW) under allocation No.~G103-2555. MG acknowledges financial support provided by the Slovak Research and Development Agency under Contract No. APVV-25-0066, and by the Ministry of Education, Research, Development and Youth of the Slovak Republic, provided under Grant No. VEGA 1/0104/25 and the Slovak Academy of Sciences project IMPULZ IM-2021-42. PKr and JMa acknowledge funding by the German Research Foundation (DFG) within the Collaborative Research Center “ChemPrint” (project 538767711, CRC 1719). We acknowledge Elettra Sincrotrone Trieste for providing access to its synchrotron radiation facilities. The research leading to this result has been supported by the project CALIPSOplus under Grant Agreement 730872 from the EU Framework Programme for Research and Innovation HORIZON 2020.

\section*{Conflict of Interest}

Viera Skákalová, Peter Kotrusz, and Martin Hulman
are named inventors on European patent application
EP~24195344.7 (EP~4699979~A1), concerning methods
for surface deposition of graphene-based two-dimensional
heterostructures. The patent application does not cover the SinGO method, the subject of the paper, and therefore, it does not present any conflict of financial interest. The remaining authors declare
no competing financial interests.

\section*{Data Availability Statement}

The data supporting the findings of this study are
available through University of Vienna Phaidra repository at [DOI to be added after acceptance]. Additional data are available from the corresponding
authors upon reasonable request.
\newpage
\bibliography{bibliography, references_KM_library}









\clearpage
\thispagestyle{empty}

\begingroup
\setstretch{1.2}

\vspace*{0.12\textheight}

\begin{center}

{\Large\bfseries Supporting Information\par}

\vspace{1.5cm}

{\LARGE\bfseries
Low-Temperature Synthesis of Graphene-Confined
Two-Dimensional Metal Iodides
\par}

\vspace{1.2cm}

{\normalsize
Viera Sk\'akalov\'a, Thuy An Bui, Peter Kotrusz, Marcin Kurpas,\\
Martin Luk\'a\v{c}, Paulina Jureczko, Martin Gmitra, Marian Precner,\\
Peter Hut\'ar, Martin Hulman, Philipp Kraus, Janina Maultzsch,\\
Clemens Mangler, Igor Píš, Federica Bondino, Karol Hricovini,\\
Christine Richter, Sarath Sasi, J\'an Min\'ar, Peter Bencok,\\
Manuel Längle, Kimmo Mustonen
\par}

\vspace{1.2cm}

{\small
Correspondence:\\[0.3em]
viera.skakalova@savba.sk\\
kimmo.mustonen@univie.ac.at
\par}

\end{center}

\endgroup


\clearpage

\renewcommand{\thepage}{S\arabic{page}}
\setcounter{page}{1}
\pagestyle{plain}

\renewcommand{\thesection}{S\arabic{section}}
\setcounter{section}{0}

\renewcommand{\thefigure}{S\arabic{figure}}
\setcounter{figure}{0}

\renewcommand{\thetable}{S\arabic{table}}
\setcounter{table}{0}

\renewcommand{\theequation}{S\arabic{equation}}
\setcounter{equation}{0}


\section{Supplementary Material}

\subsection{Distribution of AgI across graphene thickness domains}

\begin{figure}[!h]
    \centering
    \includegraphics[width=0.78\linewidth]{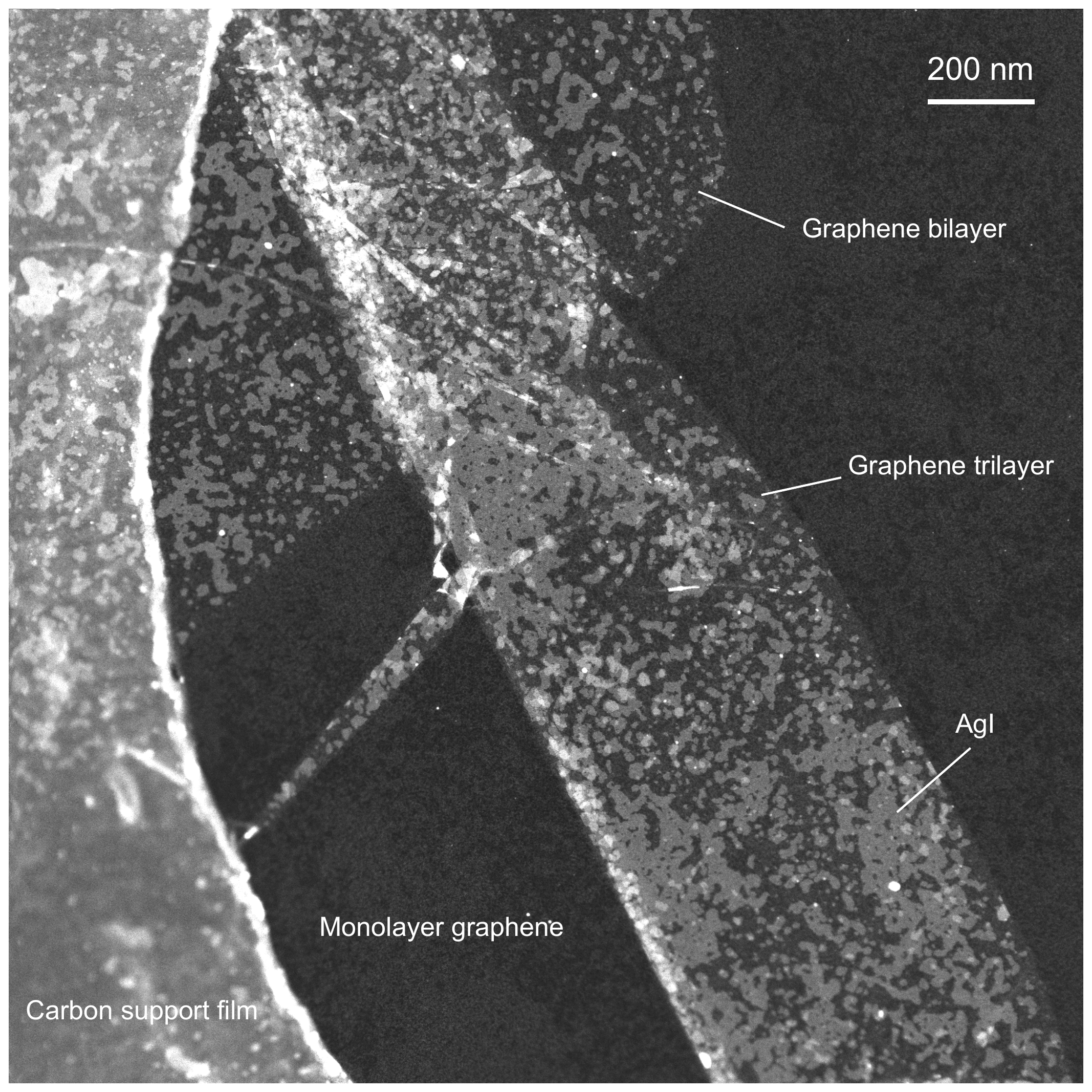}
    \caption{\textbf{AgI islands and interconnected domains in graphene pockets.} AgI crystallites are observed in the folded graphene region (approximately 50\% coverage) and the bilayer region (approximately 30\% coverage), but not on the surrounding monolayer graphene. At higher coverage, individual AgI islands form interconnected crystalline domains.}
    \label{fig:interconnected}
\end{figure}

Figure~\ref{fig:interconnected} illustrates the distribution of AgI crystals across regions of different graphene thicknesses. In this example, a graphene fold extends from the bottom to the top of the field of view, with an AgI coverage of approximately 50\% in the folded region. The surrounding monolayer graphene contains no AgI crystals, and the faint background contrast variations originate from amorphous carbon contamination. The bilayer graphene region at the top of the image also contains AgI crystals, although with a lower coverage of approximately 30\%.

\newpage

\subsection{Electron-beam sensitivity of unencapsulated metal iodides}
\begin{figure}[!h]
    \centering
    \includegraphics[width=0.95\linewidth]{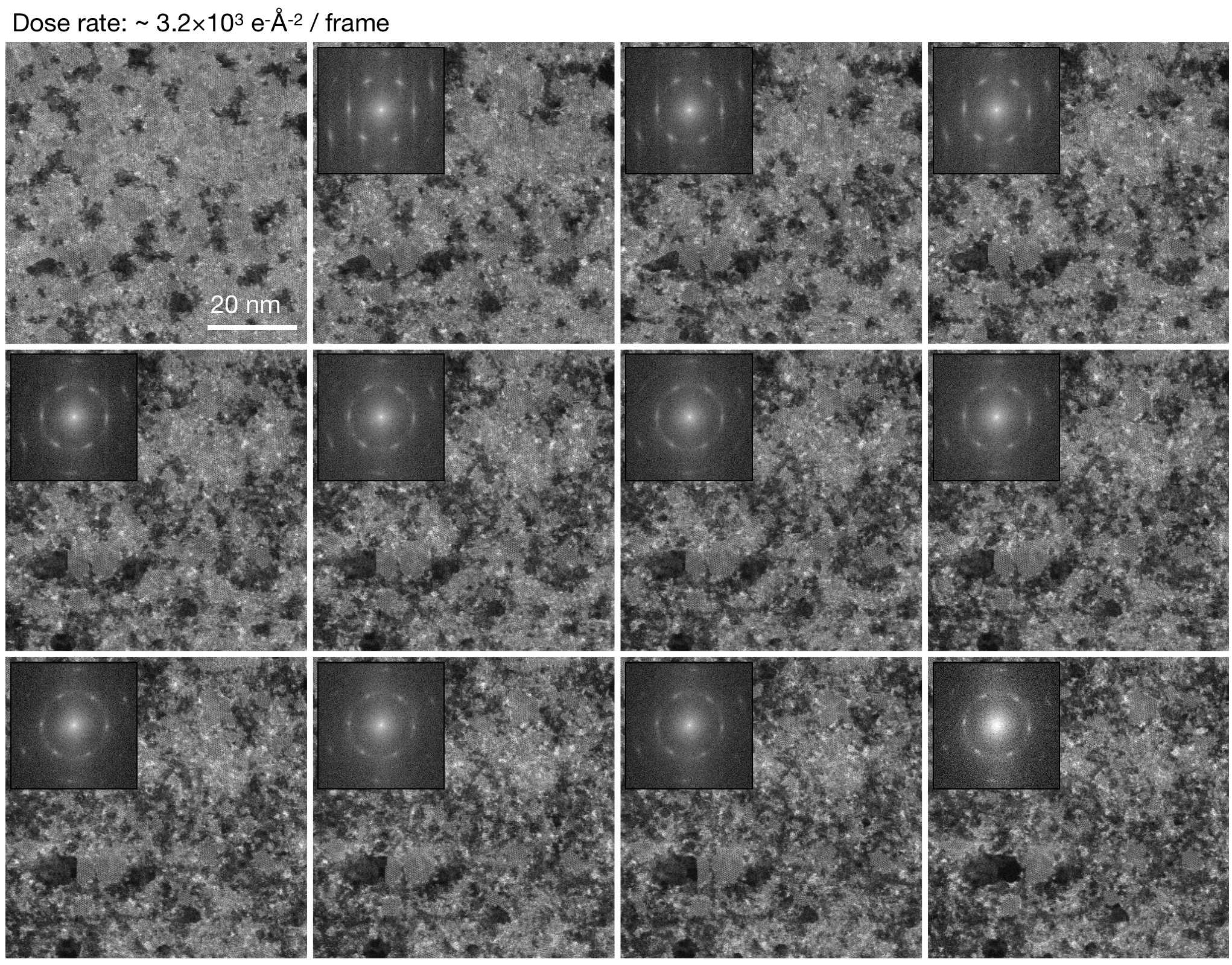}
\caption{\textbf{Electron-beam-induced decomposition of AgI on
monolayer graphene.} The image series shows the gradual
decomposition of an unencapsulated AgI crystal under electron
irradiation. The electron dose was approximately
$3.2 \times 10^3$ e$^-$/\AA$^2$ per frame.
The field of view is approximately 67 nm in each frame. Fourier transforms of each frame are shown as insets.}
    \label{fig:supplement_AgIdecomposing}
\end{figure}

Although the studied metal iodides exhibit varying degrees of air sensitivity, some can survive exposure to ambient conditions. However, imaging them without encapsulation additionally requires the crystals to withstand the 10 h vacuum bake at 180~$^\circ$C needed to introduce STEM samples into our vacuum system. Only rarely are both conditions met, and AgI was the only material in this study that could be observed directly on monolayer graphene. Even then, the crystals are extremely beam-sensitive, as demonstrated in Figure~\ref{fig:supplement_AgIdecomposing}, showing a large AgI flake rapidly decomposing under electron irradiation. Numerous pores are already visible in the first frame, indicating that the crystal has undergone considerable damage during the initial observation, with an estimated preceding dose of at least $3 \times 10^3$ e$^-$/\AA$^2$. In subsequent frames, the pores progressively grow larger until the crystal is nearly completely degraded after an additional cumulative electron dose of only $3.5 \times 10^4$ e$^-$/\AA$^2$.

\newpage
\subsection{Electron-beam-induced growth of 2D Bi}

\begin{figure}[!h]
    \centering
    \includegraphics[width=0.78\linewidth]{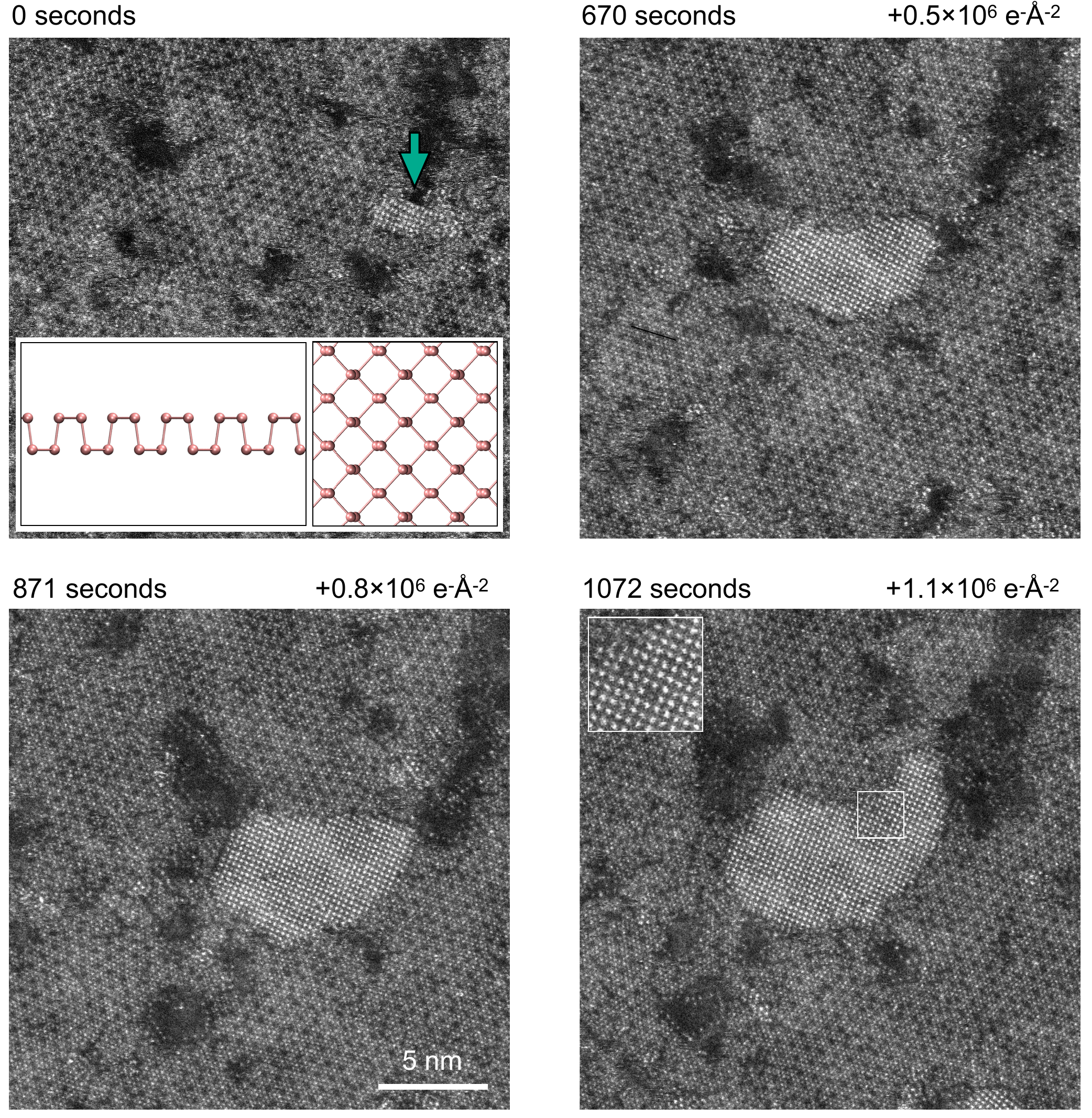}
    \caption{\textbf{Electron-beam-induced decomposition of BiI$_3$.}
    The upper-left frame ($t = 0$) shows an approximately 3 nm
    2D Bi nanocrystal at an arbitrarily chosen time during STEM imaging. The puckered atomic structure of the 2D Bi is shown in the inset.
    Subsequent frames reveal the gradual growth of the Bi crystal
    with increasing cumulative electron dose.}
    \label{fig:supplement_2DBi}
\end{figure}

Electron irradiation of graphene-confined BiI$_3$ leads to its gradual decomposition and, occasionally, the formation of crystalline 2D bismuth, as illustrated in Figure~\ref{fig:supplement_2DBi}. An approximately 3~nm Bi crystallite is already present in the initial frame and gradually grows with increasing electron dose, likely incorporating Bi atoms released from decomposing BiI$_3$ and pre-existing Bi adatoms within the graphene interlayer space. The observed structure is consistent with the recently reported puckered $\alpha$-Bi(110) bilayer~\cite{zhao_realization_2025}. Its two-atomic-layer thickness is further supported by vacancy-type defects revealing Bi atoms in the underlying layer (inset in the last frame).

\newpage

\subsection{Crystallite size distribution and fill factor of FeI$_2$}

\begin{figure}[!h]
    \centering
    \includegraphics[width=1.0\linewidth]{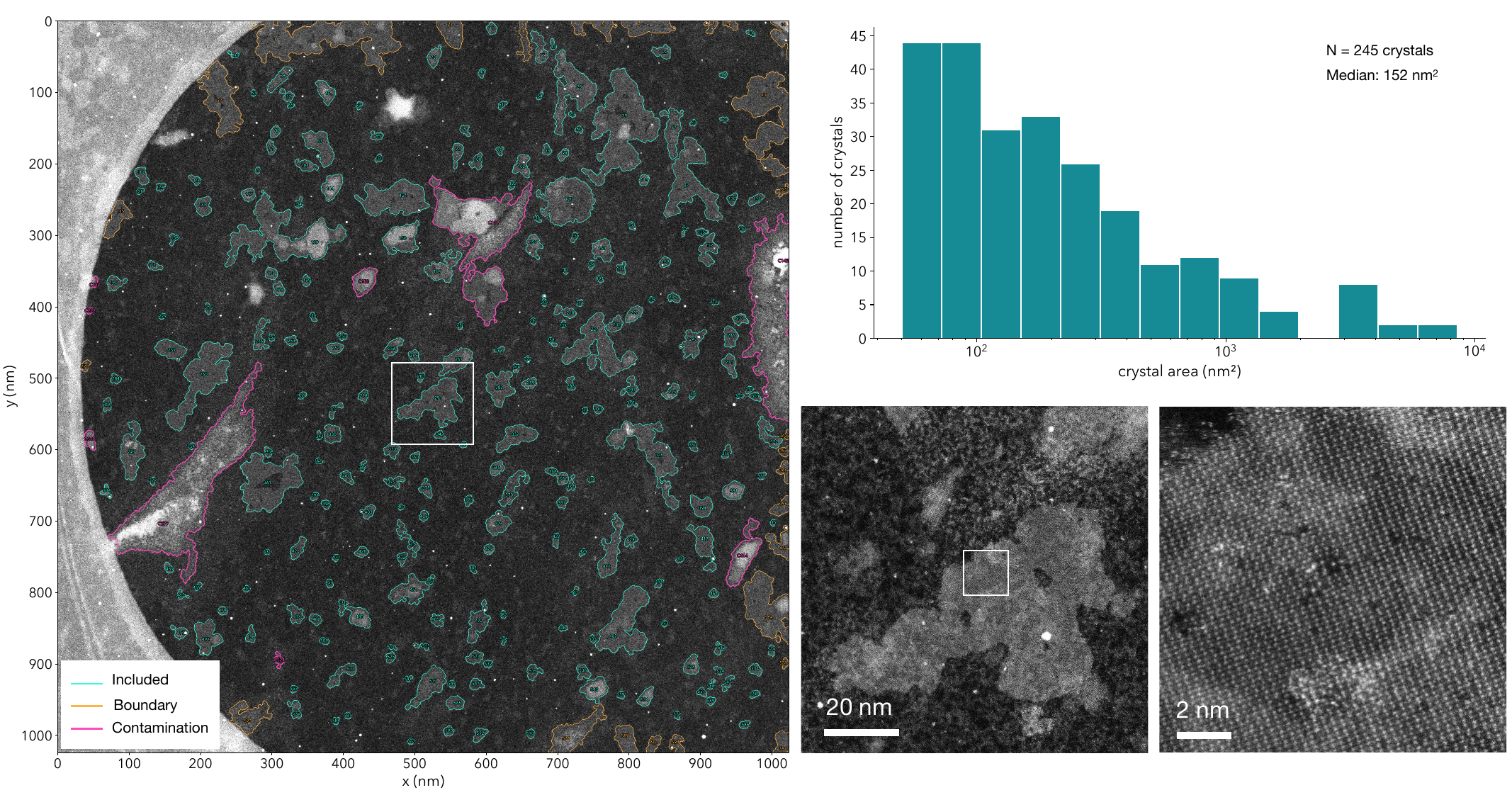}
    \caption{\textbf{Size distribution of FeI$_2$ crystallites.} The overview image shows a trilayer graphene region containing sparsely distributed FeI$_2$ crystallites (turquoise) and patches of amorphous contamination (magenta). Regions marked in orange indicate crystallites that are only partially visible. The FeI$_2$ coverage here is ca. 15.9\% of the visible area.}
    \label{fig:FeI2_size}
\end{figure}

The crystallite size and coverage vary considerably between different metal iodides. For instance, AgI typically exhibits a coverage exceeding 50\%, whereas FeI$_2$ shows substantially lower coverage, typically around 10--20\%. In the example shown in Figure~\ref{fig:FeI2_size}, the measured coverage is 15.9\%. The median crystallite size is 152 nm$^2$, corresponding to an equivalent circular diameter of ca. 13.9 n (N=245) .

\newpage
\subsection{X-ray Absorption Spectroscopy}

The interpretation of the transition-metal L$_{2,3}$-edge XANES spectra is based on comparisons with reference spectra of bulk metal iodides and chemically or structurally analogous compounds. Unlike CrI$_3$, NiI$_2$, and CuI, MnI$_2$, FeI$_2$, and CoI$_2$ lack reported XANES reference spectra. For these compounds, spectral assignments are therefore based on comparisons with the characteristic multiplet structures of the corresponding transition-metal ions in analogous compounds, considering their oxidation states, coordination geometries, ligand-field strengths, and charge-transfer interactions.

\textbf{Cr L$_{2,3}$-edge XANES.} The Cr L$_{2,3}$-edge XANES spectrum of CrI$_3$-rGO (Figure~\ref{fig:XANES}a) exhibits three distinct features in the L$_3$-edge region, labeled \textit{a}, \textit{b}, and \textit{c}, at 575.4, 576.6, and 577.6 eV, respectively. The energies of features \textit{a} and \textit{b} agree well with the main L$_3$-edge peaks reported for pristine CrI$_3$~\cite{Shao2021,Pathiraja2025,Caha2025}, and are consistent with Cr$^{3+}$ ions in an octahedral iodide coordination environment. Feature \textit{c}, however, occurs at a higher photon energy than expected for CrI$_3$ and may originate from Cr-containing impurities or degradation products, such as Cr$_2$O$_3$ or Cr(OH)$_3$. This interpretation is consistent with the reported degradation of CrI$_3$ under ambient conditions~\cite{Caha2025} and the characteristic spectroscopic signatures of chromium oxides and hydroxides~\cite{Wang_Alrehaily2017}.

\textbf{Mn L$_{2,3}$-edge XANES. }The Mn L$_{2,3}$-edge XANES spectrum of MnI$_2$-rGO (Figure~\ref{fig:XANES}b) exhibits a narrow and intense L$_3$-edge feature centered at approximately 640.8 eV, accompanied by a characteristic multiplet envelope comprising features \textit{a–d}. This spectral signature is consistent with predominantly high-spin Mn$^{2+}$ in a relatively ionic coordination environment~\cite{Cramer1991,Nemrava2017,Garvie1994,Mellin2023}. High-spin Mn$^{2+}$ compounds typically exhibit a relatively sharp L$_3$-edge maximum in the 639–641 eV range, accompanied by additional multiplet features at higher energies. In octahedrally coordinated Mn$^{2+}$ compounds, a low-energy multiplet feature (\textit{a}) may also be observed, with its intensity and separation depending on the ligand field, local symmetry, covalency, and charge-transfer interactions~\cite{Cramer1991,Nemrava2017}. Compared with the spectra reported for Mn$^{2+}$ compounds containing more strongly interacting ligands, such as MnF$_2$~\cite{Cramer1991} and MnO~\cite{Nemrava2017,Bourdelle2021,Mellin2023}, the relatively weak low-energy shoulder observed for MnI$_2$-rGO is consistent with the weaker ligand field expected for iodide coordination.

\begin{figure}[!b]
    \centering
    \includegraphics[width=1\linewidth]{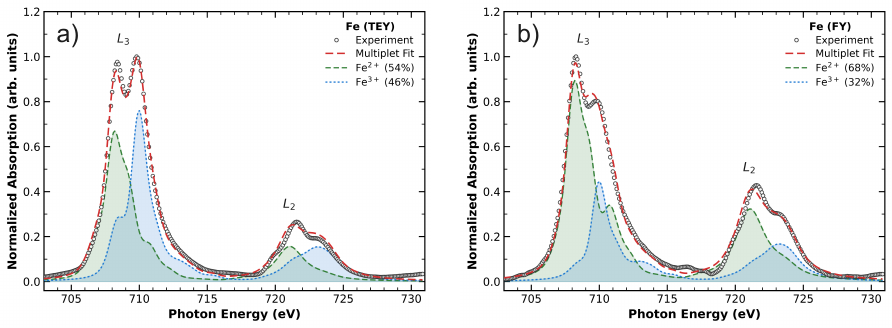}
    \caption{Experimental and simulated Fe $L_{2,3}$-edge XANES spectra of FeI$_2$-rGO. (a) XANES spectra measured in total electron yield (TEY) mode and (b) in fluorescence yield (FY) mode. The simulated spectra were obtained as linear combinations of the calculated spectra for Fe$^{2+}$ and Fe$^{3+}$ in octahedral coordination.}
    \label{fig:FeXANES-Supp}
\end{figure}

\textbf{Fe L$_{2,3}$-edge XANES.} 
Figure~\ref{fig:FeXANES-Supp} shows the Fe $L_{2,3}$-edge XANES spectra of FeI$_2$-rGO measured simultaneously in total electron yield (TEY) and fluorescence yield (FY) modes at 20 K and 1.5 T. TEY probes the near-surface region ($\approx$ 5--10 nm), whereas FY is more bulk-sensitive ($\approx$ 10$^2$--10$^3$ nm). Ligand-field multiplet calculations were used to decompose the spectra into contributions from Fe$^{2+}$ and Fe$^{3+}$ in octahedral ($O_h$) symmetry. The Fe$^{2+}$ contribution is attributed to graphene-confined 2D FeI$_{2}$, whereas the Fe$^{3+}$ contribution is assigned to an $\alpha$-Fe$_2$O$_3$ (hematite)-like ~\cite{Sassi2017, Crocombette1995} surface impurity or passivation phase formed under ambient conditions. The larger Fe$^{3+}$ fraction in TEY than in FY shows that Fe$^{3+}$ is enriched near the surface, while Fe$^{2+}$ remains the predominant oxidation state in the bulk.

The Fe$^{2+}$ (3d$^{6}$) and Fe$^{3+}$ (3d$^{5}$) spectra in $O_h$ symmetry were calculated with semi-empirical ligand-field multiplet theory in Quanty \cite{Haverkort2012,Haverkort2016}, using atomic Slater–Condon integrals and spin–orbit parameters from Cowan's Hartree–Fock code \cite{Cowan1981}. The calculations include the 1.5 T field along the beam and a Boltzmann population at 20 K; charge transfer was not included. The crystal-field splitting $10Dq$ and the Slater scaling of each ion, and the energy shift of Fe$^{3+}$ relative to Fe$^{2+}$, were fitted. The stronger Slater reduction for Fe$^{3+}$ reflects the more covalent oxide bonding  \cite{deGroot2008}. TEY and FY were fitted jointly with one set of physical parameters (Table~\ref{tab:Fe_parameters}); only the fractions, the edge-step heights and the FY saturation differ between the two modes. The spectra were broadened with a Lorentzian (core-hole lifetime) and a Gaussian (resolution and disorder). The larger Lorentzian width at $L_2$ describes the $L_2L_3M$ Coster–Kronig decay \cite{deGroot2008,Campbell2001}; as a core-hole lifetime effect it applies to both TEY and FY. The FY spectrum was calculated as fluorescence yield, including the state dependence of the fluorescence decay \cite{deGroot1994}, and saturation of the total FY (both components together) was corrected following Tröger et al. \cite{Troger1992}. A 2:1 arctangent edge step was added to the calculated spectra.

\begin{table}[!b]
\centering
\caption{Parameters used for ligand-field multiplet modeling (Quanty) of the experimental Fe $L_{2,3}$-edge XANES spectra. FWHM stands for full width at half maximum.}
\label{tab:Fe_parameters}
\begin{threeparttable}
\centering
\begin{tabular}{p{4.0cm}p{5.0cm}p{5.0cm}}
\headrow
Parameter &
Fe$^{2+}$ (FeI$_2$)&
Fe$^{3+}$ (Fe$_2$O$_3$)\\

Symmetry
& Octahedral (O$_h$)
& Octahedral (O$_h$) \\

Electronic Configuration
& 3d$^6$
& 3d$^5$ \\

Crystal Field Splitting (10Dq)
& 0.59 eV
& 1.43 eV \\

Slater Scaling Factor ($F_k$, $G_k$)
& 78\%
& 63\% \\

Energy Shift ($\Delta E_{\rm chem}$)
& Ref. ($L_3$ max. @ 708.2 eV)& +1.8 eV ($L_3$ max. @ 710.0 eV)\\

Lorentzian FWHM ($L_3$)
& 0.7 eV& 0.7 eV\\

Lorentzian FWHM ($L_2$)
& 1.7 eV& 1.7 eV\\

Gaussian FWHM
& 0.7 eV (incl. 0.35 eV data smoothing)& 0.7 eV (incl. 0.35 eV data smoothing)\\

Relative Fraction (TEY)
& 54\%& 46\%\\

Relative Fraction (FY)
& 68\%& 32\%\\

FY Saturation, whole sample
(background absorption $\mu_{\rm bg}$)
& $\mu_{\rm bg} = 1.7 \pm 0.2$ (FY only)
& $\mu_{\rm bg} = 1.7 \pm 0.2$ (FY only) \\

\hline
\end{tabular}
\end{threeparttable}
\end{table}

\textbf{Co L$_{2,3}$-edge XANES.} The Co L$_{2,3}$-edge XANES spectrum of CoI$_2$ (Figure~\ref{fig:XANES}d) exhibits a multiplet structure that is particularly well resolved in the L$_3$-edge region, with features labeled \textit{a–e}. This spectral structure is characteristic of Co$^{2+}$ ions coordinated by six ligands in an octahedral geometry~\cite{Singh2009}. Although the spectrum resembles that reported for CoO, several spectral characteristics, including the shape of the L$_2$ edge, the relative intensities of features \textit{a} and \textit{e} compared with the main feature \textit{b}, and the more closely spaced multiplet features \textit{b–d}, are more consistent with spectra reported for cobalt dihalides~\cite{WangLiu2017}. Furthermore, the observed L$_3$/L$_2$ intensity ratio of approximately 3 exceeds the value of 2.15 reported for CoO~\cite{Bora2015}, further supporting the assignment to CoI$_2$ rather than CoO.

\textbf{Ni L$_{2,3}$-edge XANES.} The Ni L$_{2,3}$-edge XANES spectrum of NiI$_2$-rGO (Figure~\ref{fig:XANES}e) exhibits a main absorption feature at 852.6 eV (\textit{a}), assigned to the $2p \rightarrow 3d$ transition in Ni$^{2+}$, corresponding to the $2p^6 3d^8 \rightarrow 2p^5 3d^9$ excitation. The satellite features at approximately 2.8 and 4.5 eV above the main peak, labeled \textit{b} and \textit{c}, respectively, are attributed to charge-transfer transitions involving ligand-hole states ($2p^6 3d^9\underline{L} \rightarrow 2p^5 3d^{10}\underline{L}$). These features are characteristic of Ni$^{2+}$ ions in NiI$_2$~\cite{Occhialini2024,vanDerLaan1986,Tseng2025}, further supporting the formation of NiI$_2$-rGO.

\textbf{Cu L$_{2,3}$-edge XANES.} The Cu L$_{2,3}$-edge XANES spectrum of CuI-rGO (Figure~\ref{fig:XANES}f) exhibits a main absorption maximum at 936.2 eV, assigned to a transition involving Cu 4s-derived states localized in the vicinity of Cu$^{+}$ cations, corresponding to the $2p^6 3d^{10} \rightarrow 2p^5 3d^{10}4s^1$ excitation~\cite{Generalov2011}. The main absorption maximum and the associated fine-structure feature (\textit{d}) are characteristic of CuI and agree well with previously reported CuI XANES spectra~\cite{mustonen_toward_2022,Generalov2011,Hayakawa2021}. An additional absorption feature at 931.0 eV may be associated with a minor CuO contribution, corresponding to the $2p \rightarrow 3d$ transition in Cu$^{2+}$ ($2p^6 3d^9 \rightarrow 2p^5 3d^{10}$)~\cite{Hayakawa2021}. However, a similar low-energy feature has also been reported for CuI encapsulated in single-wall carbon nanotubes and attributed to interactions between CuI and the carbon nanotube~\cite{Generalov2011}.

\subsection{Iodine-containing residues in rGO}

\begin{figure}[!b]
    \centering

\includegraphics[width=0.65\linewidth]{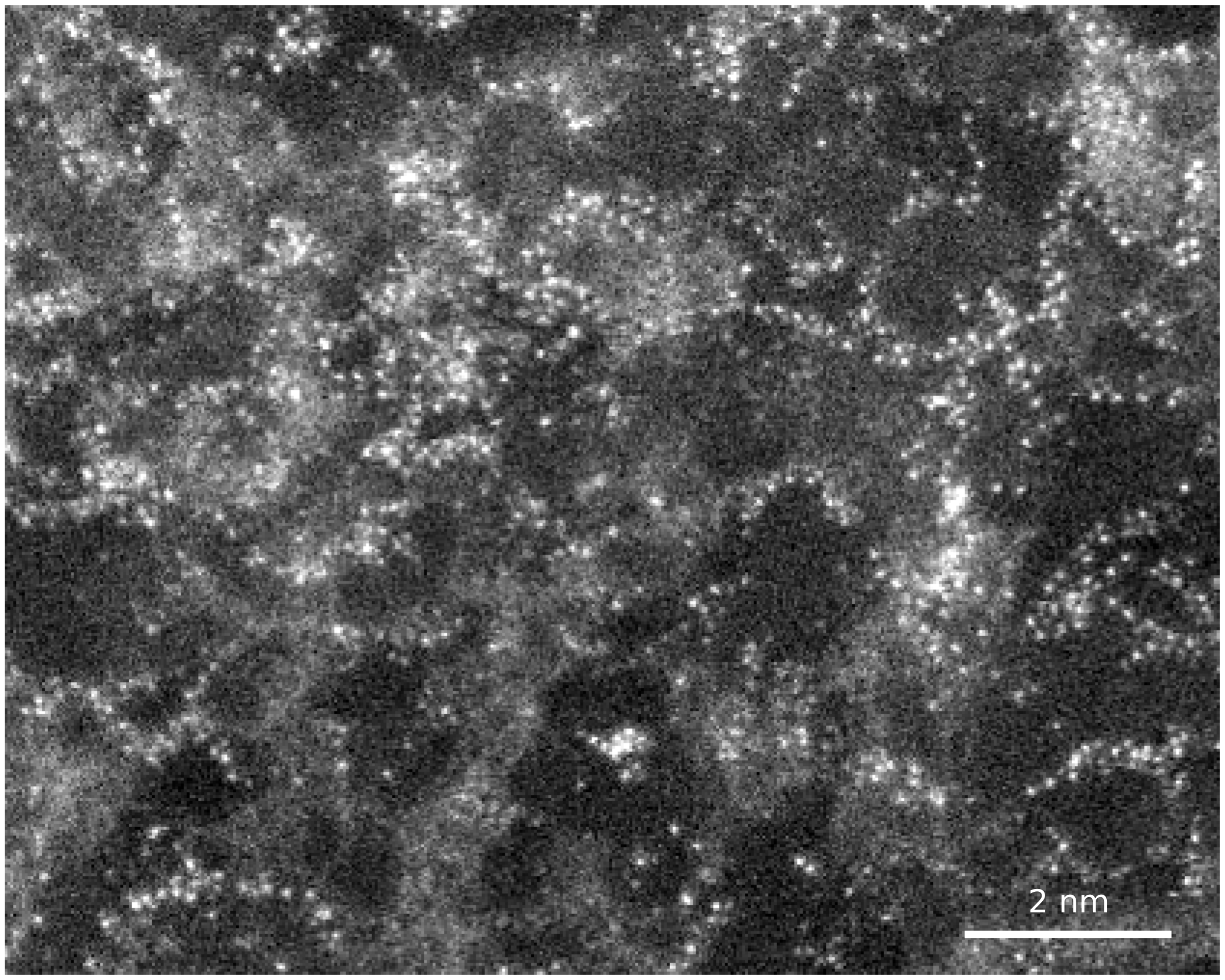}

\caption{\textbf{Iodine-containing residues in rGO.} STEM image showing elongated, chain-like structures tentatively attributed to iodine-containing residues. The structures are frequently associated with carbon contamination and the edges of small graphitic fragments~\cite{mustonen2025science}.}
    \label{fig:chains}
\end{figure}

Figure~\ref{fig:chains} shows elongated, chain-like structures in rGO, which we attribute to iodine-containing residues. The presence of these structures may contribute to the suppression of intrinsic Raman features of the confined metal iodides, consistent with the effects of iodine species reported in Ref.~\cite{Chen2025} and discussed in the main text. Iodine-containing species can form during the reduction of GO with HI and may remain trapped between the resulting graphene layers. We speculate that these species escape more readily from exposed monolayer regions, whereas confinement within thicker rGO may promote their retention, potentially explaining the persistence of iodine-related Raman signatures even after heating. Such residues may therefore coexist with the synthesized metal iodides despite the consumption of iodide during the SinGO process. The elongated structures are frequently observed along the edges of small graphitic fragments and in regions of carbon contamination, similar to observations in our previous study of graphene-confined AgI~\cite{mustonen2025science}. Electron irradiation may influence their mobility and arrangement during STEM imaging, while their precise atomic structure and bonding configuration remain uncertain.

\end{document}